\documentclass[letterpaper]{article} 
\usepackage{aaai2027}  
\usepackage[hyphens]{url}  
\usepackage{graphicx} 
\usepackage{natbib}  
\usepackage{caption} 
\usepackage{algorithm}
\usepackage{algorithmic}
\usepackage{amsmath}
\usepackage[table]{xcolor} 
\definecolor{ourblue}{gray}{0.95} 

\usepackage{newfloat}
\usepackage{listings}
\DeclareCaptionStyle{ruled}{labelfont=normalfont,labelsep=colon,strut=off} 
\floatstyle{ruled}
\newfloat{listing}{tb}{lst}{}
\floatname{listing}{Listing}

\usepackage{booktabs}

\title{DAR-Dub: A Multi-Agent Director-Actor-Reviewer Framework for Scenario-level Emotionally Consistent Movie Dubbing}
\author{
    Qinglei Wang\textsuperscript{\rm 1,2},
    Fan Yang\textsuperscript{\rm 1,2*},
    Yuhang Cheng\textsuperscript{\rm 1,2},
    Lin Chen\textsuperscript{\rm 3$^\dagger$},\\
    Leyang Wang\textsuperscript{\rm 4},
    Huaye Zhang\textsuperscript{\rm 5},
    Jikai Wang\textsuperscript{\rm 4}
}
\affiliations{
    \textsuperscript{\rm 1}Chengdu Institute of Computer Applications, Chinese Academy of Sciences\\
    \textsuperscript{\rm 2}University of Chinese Academy of Sciences\\
    \textsuperscript{\rm 3}Beijing Technology and Business University\\
    \textsuperscript{\rm 4}University of Science and Technology of China\\
    \textsuperscript{\rm 5}Zhejiang University\\
    wangqinglei25@mails.ucas.ac.cn
}

\begin{document}

\maketitle
\begingroup
\renewcommand{\thefootnote}{}
\footnotetext{$^{*}$Corresponding author \, $^{\dagger}$Project leader.}
\endgroup

\begin{abstract}
Movie dubbing aims to generate speech that aligns temporally and emotionally with video clips. However, existing methods often focus on isolated utterances, simplifying the complex dubbing process into fragmented workflows. This overlooks the script-driven nature of professional dubbing, failing to capture inter-character emotional dependencies, interaction tension, and iterative refinement mechanisms in multi-speaker scenarios. To address these challenges, we propose \textbf{DAR-Dub}, a scenario-level movie dubbing framework. Specifically, we first construct \textbf{DAR-Animation}, a scenario-level benchmark of 100 movies comprising approximately 120 hours of speech across about 2,400 scenarios, and introduce evaluation metrics \textbf{SECT} and \textbf{SEACCC} to respectively assess speaker emotional transition naturalness and global emotional consistency. We then develop a closed-loop multi-agent architecture comprising a Director, Actor, and Reviewer to enable feedback-driven performance refinement and RAG-based knowledge accumulation. Furthermore, we design \textbf{EmotionGateformer} within the Actor agent to implement a two-stage dubbing paradigm, simulating professional emotional cognition by fusing multimodal guidance and scenario-level context for emotional brewing prior to utterance-level generation. Extensive experiments demonstrate that DAR-Dub significantly outperforms state-of-the-art methods in emotional consistency, interaction quality, and scenario-level naturalness.
\end{abstract}


\section{Introduction}
Movie Dubbing, widely referred to as Visual Voice Cloning (V2C) \cite{v2c_2022}, has emerged as a crucial frontier in Artificial Intelligence Generated Content (AIGC) \cite{cao2025survey}. This task aims to synthesize high-quality speech from a script that replicates a character's distinctive timbre while maintaining temporal synchronization and affective alignment with the visual performance in a silent animated clip \cite{fang2026can}. As global demand for animated film production and short-video creation surges, modeling complex emotional and social signals via multi-agent systems to achieve scenario-level emotionally authentic, expressive character performance has become an imperative challenge for the multimedia community.
\begin{figure}[t]
  \centering
  \includegraphics[width=\linewidth]{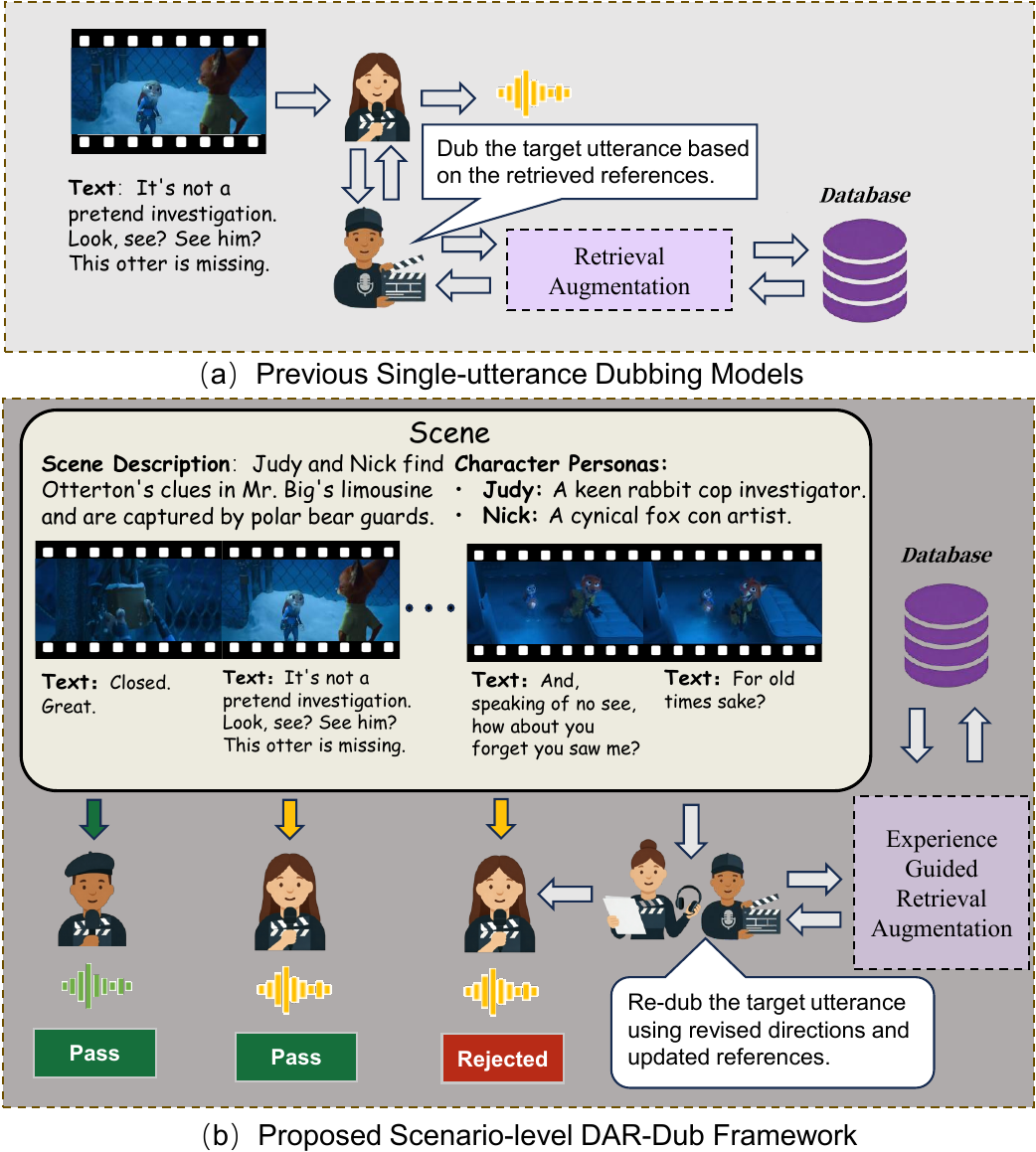}
  \caption{(a) Previous models focus on one-shot dubbing of isolated utterances. (b) Proposed DAR-Dub framework enhances emotional expressiveness through scenario-level emotional modeling and iterative refinement.}
  \label{fig:comparison}
\end{figure}

Recent years have observed substantial progress in automated movie dubbing. Early works like Neural Dubber \cite{hu2021neural} leveraged cross-modal attention for lip-sync \cite{chen2026first}, while StyleDubber \cite{cong2024styledubber} shifted toward multi-scale style modeling. Most recently, AuthenticDubber \cite{liu2025authentic} pioneered a ``Director-Actor'' paradigm using emotional reference video.

Despite these advancements, existing models simplify dubbing by overlooking director-actor-reviewer collaboration. As shown in Figure~\ref{fig:comparison}(a), previous frameworks rely on direct cross-modal mapping without prior preparation, failing to capture complex scenario-level emotional dynamics and speaker interactions. In contrast, professional studios require actors to internalize scenario-level cues under a director's guidance. To emulate this, we propose DAR-Dub (Figure~\ref{fig:comparison}(b)), introducing a Director-Actor-Reviewer loop: the Director provides global guidance, the Reviewer offers feedback for iterative refinement, and high-quality outputs are temporarily cached in a scene buffer for continuous knowledge accumulation.

However, to train and verify such scenario-level multi-speaker interaction capabilities, existing sentence-level datasets (e.g., V2C-Animation) are no longer adequate. This limitation necessitates the construction of a novel scenario-level dataset to fully unlock the potential of multi-agent dubbing architectures, shifting single-pass dubbing into a feedback-driven, scenario-level generative process. 

The main contributions are summarized as follows:
\begin{itemize}
\item We propose the \textbf{DAR-Dub }framework and the \textbf{DAR-Animation }dataset, a comprehensive 100-movie corpus of approximately 120 hours containing 109,632 utterances across 2,400 scenarios. This shifts traditional one-shot generation into a feedback-driven iterative knowledge accumulation process.
\item We introduce a scenario-level evaluation protocol by proposing \textbf{SECT} to measure speaker emotional transition naturalness and adopting \textbf{SEACCC} to evaluate global emotional consistency.
\item We develop the \textbf{EmotionGateformer} module to implement a two-stage paradigm, simulating the professional process of internal emotional brewing prior to its application to scenario-level performance.
\item We conduct extensive experiments showing that DAR-Dub significantly outperforms state-of-the-art methods in global emotional consistency and interaction quality.
\end{itemize}

\section{Related Work}
\subsection{Multi-Agent Systems and Movie Dubbing}
While multi-agent systems have transitioned from rule-based coordination to experience-driven generative agents with iterative feedback mechanisms \cite{park2023generative,yao2023react,madaan2023selfrefine,asai2024selfrag,hong2024metagpt}, they have not yet been applied to scenario-level vocal dubbing. Concurrently, movie dubbing has progressed from temporal synchronization \cite{hu2021neural} to expressive, zero-shot scene-adaptive generation \cite{liu2025authentic,liu2026funcineforgeun,zheng2025mmmovie,ngudiflowdubber}, but existing approaches still operate in an open-loop manner and treat dubbing as isolated utterances, neglecting global emotional trajectories and multi-turn speaker interactions. Moreover, standard ``LLM-as-Judges'' evaluation paradigms \cite{huang2024vbench,kim2024prometheus2,wang2025speechllm} are rarely tailored for scenario-level emotional alignment. DAR-Dub bridges these gaps by establishing a closed-loop dubbing framework with a Reviewer agent that provides explicit feedback for iterative refinement. By incorporating EmotionGateformer and a dynamically expanding RAG database, our system ensures holistic scenario-level affective modeling and global consistency without requiring parameter updates.

\subsection{Existing Dubbing Datasets}
Existing dubbing datasets, such as the utterance-level V2C-Animation \cite{v2c_2022} and studio-controlled GRID \cite{grid2006cooke}, neglect script-driven multi-speaker interactions and scene dynamics, leading to inconsistent emotional trajectories. To enable scenario-level modeling, we present the DAR-Animation dataset.

\section{The DAR-Animation Dataset}
To overcome the limitations of utterance-level benchmarks and support long-term affective modeling, this section presents the construction pipeline and annotation design of the DAR-Animation dataset. 
To demonstrate the diversity and complexity of the dataset, we present multi-dimensional statistics in the bottom half of Figure~\ref{fig:pipeline}. These distributions cover the proportions of categorical emotions, dialogue turns, movie genres, and speaker density per scenario. Together, they showcase a long-tailed emotional spectrum, rich scenario-level dialogue continuity, broad genre generalization, and complex multi-speaker interaction characteristics.

\subsection{Dataset Construction for Movie Dubbing}
\begin{figure}[t]
  \centering
  \includegraphics[width=\columnwidth]{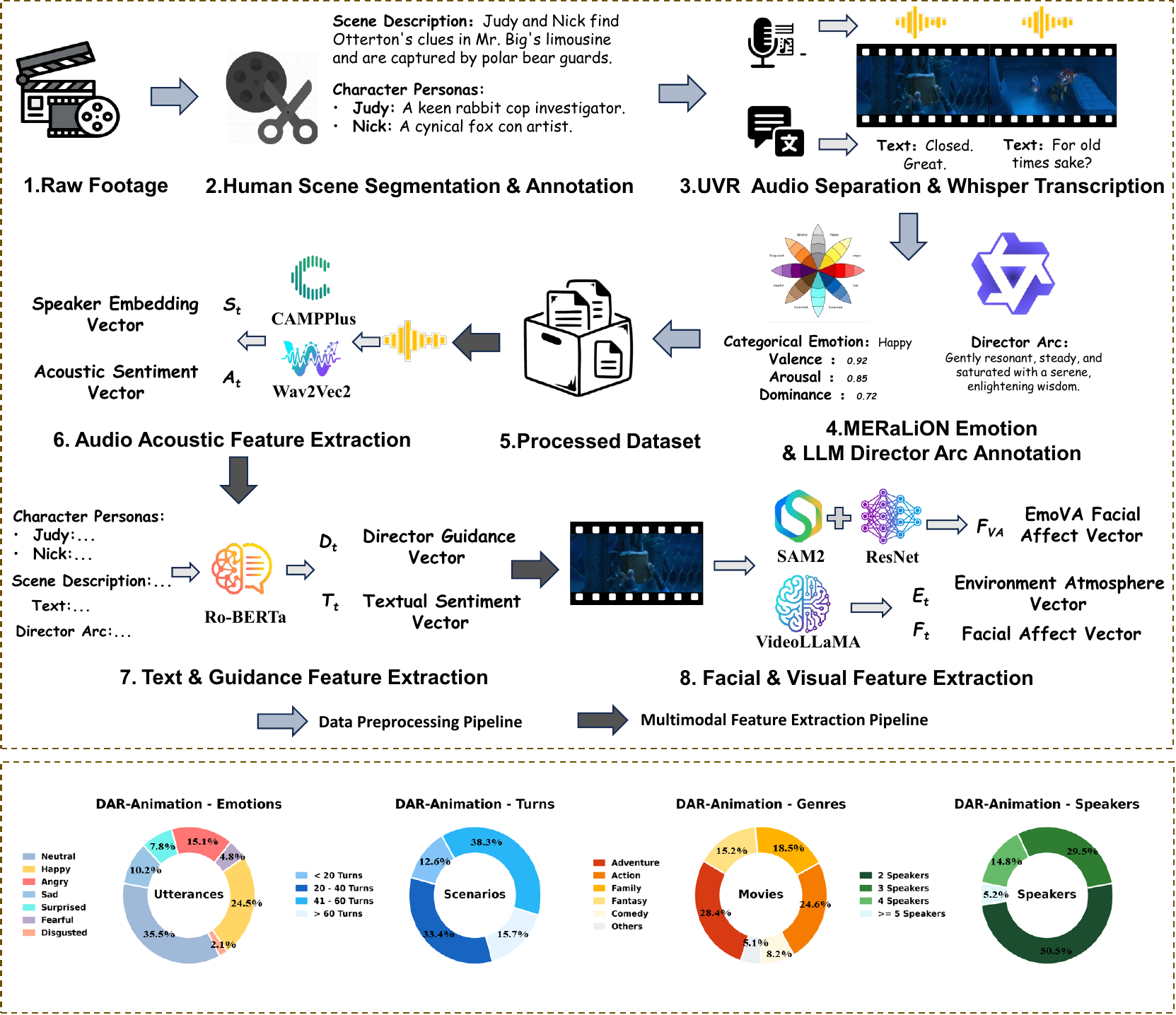}
    \caption{Overview of the proposed framework pipeline and dataset statistics. Top: The overall pipeline of data preprocessing (Steps 1--5) and multimodal feature extraction (Steps 6--8). Bottom: Multi-dimensional statistics of the DAR-Animation dataset, showcasing the distributions of categorical emotions, dialogue turns per scenario, movie genres, and speaker compositions per scenario.}
  \label{fig:pipeline}
\end{figure}

We construct DAR-Animation, a scenario-level benchmark of 100 movies comprising approximately 120 hours of speech across about 2,400 scenarios and 109,632 utterances. As shown in Figure~\ref{fig:pipeline} (top, Steps 1–5), the pipeline separates vocals via UVR-MDX-NET-Voc-FT~\cite{rvc2025}, groups clips by dialogue continuity, and annotates speaker IDs and Character Personas. To mitigate speaker leakage, we adopt a franchise-aware protocol (60\% train, 10\% val, 30\% test) that isolates entire movie series and recurring characters (franchise- and character-disjoint; voice-actor identity across unrelated films is not strictly disjoint). Categorical and dimensional emotions, extracted by MERaLiON-SER~\cite{sailor2025merlion} and audited by 6 human annotators ($\alpha=0.89$ boundary agreement, $\kappa=0.83$, $\text{ICC}=0.86$), are paired with face-visibility flags. Director Arcs are generated via Qwen3-Omni~\cite{Qwen3-Omni} (using ground-truth for training~\cite{expeL2024}; autoregressively refined via Reviewer feedback for inference~\cite{reflexion2023}). Finally, we release pre-extracted features rather than copyrighted raw videos.

\begin{figure*}[t]
  \centering
  \includegraphics[width=\textwidth]{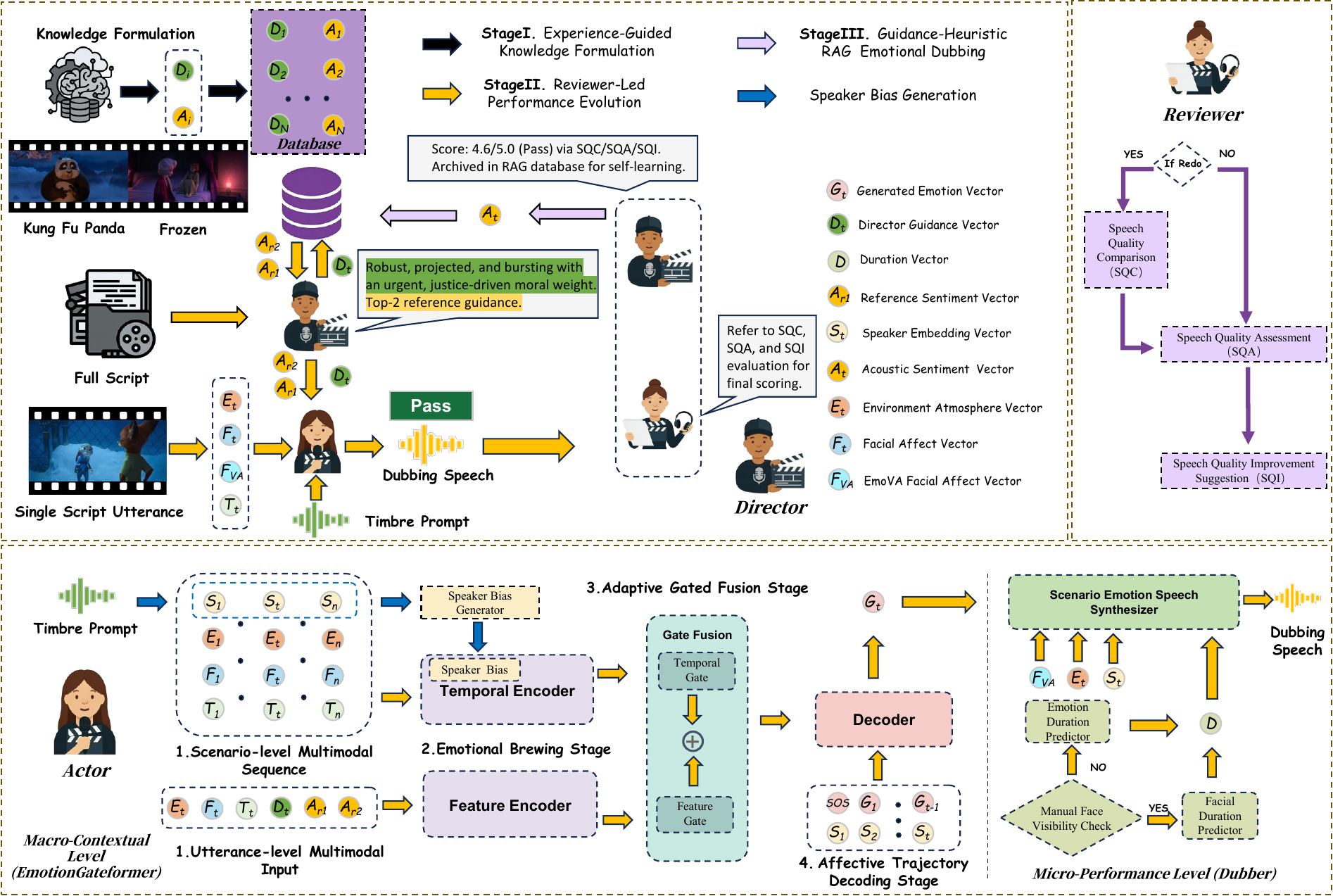} 
  \caption{Overview of the proposed DAR-Dub framework. The architecture comprises three stages: (I) Experience-Guided Knowledge Formulation for high-level guidance, (II) Guidance-Heuristic RAG Emotional Dubbing for speech synthesis, and (III) Reviewer-Led Performance Evolution for iterative refinement and knowledge accumulation.}
  \label{fig:framework}
\end{figure*}

\subsection{Multimodal Feature Extraction}
To facilitate scenario-level modeling, raw multimodal inputs for each utterance $t$ are mapped into high-dimensional affective spaces, as illustrated in the Multimodal Feature Extraction Pipeline of Figure~\ref{fig:pipeline} (top, Steps 6–8). Specifically, we extract five feature vectors: (1) Acoustic sentiment $A_t$ and speaker embedding $S_t$ are extracted via Wav2Vec2-Bert~\cite{Wav2Vec22021} and CAMPPlus~\cite{CAM2023} (using IndexTTS2~\cite{indextts22025} features). (2) Environment atmosphere $E_t$ is encoded by RTER~\cite{liu2019,hartmann2021emotionenglishroberta} from VideoLLaMA3~\cite{zhang2025videollama3} descriptions. (3) Facial affect $F_t$ is encoded from VideoLLaMA3 micro-expression text via RTER, while EmoNet~\cite{emonet2021} processes SAM 2.1~\cite{sam22025} character segmentations to derive the valence-arousal vector $F_{VA}$. (4) Textual sentiment $T_t$ is extracted directly by RTER from character personas, scene contexts, and scripts. (5) Director guidance $D_t$ is vectorized by RTER from the generated Director Arc.

\section{Method}
\subsection{Overview}
The DAR-Dub framework achieves scenario-level dubbing via a multi-agent loop (see Figure~\ref{fig:framework}), supported by a multimodal extraction pipeline (see Figure~\ref{fig:pipeline}). The Director encodes dramatic contexts, the Actor executes emotion brewing to speech synthesis, and the Reviewer provides feedback for refinement while expanding the scene buffer. This coordination ensures global emotional continuity.

\subsection{Experience-Guided Knowledge Formulation}
To simulate professional direction, Stage I (see Figure~\ref{fig:framework}) leverages a multimodal LLM Director to process dramatic contexts through a hierarchical reasoning pipeline. By integrating visual frames, scripts, and ground-truth audio, the agent internalizes the mapping to vocal execution, producing a textual Director $Arc[t]$. During dual-path vectorization, $Arc[t]$ is mapped into a 1024-D guidance vector $D_t$, while reference audio is encoded into a 1280-D sentiment vector $A_t$. These $(D_t, A_t)$ pairs are stored in the Experience-Guided Knowledge database as performance heuristics for inference.

\subsection{Guidance-Heuristic RAG Emotional Dubbing}
The Guidance-Heuristic RAG Emotional Dubbing stage (Stage II in Figure~\ref{fig:framework}) is the core execution phase where the Actor  performs dubbing. This follows a two-stage paradigm: scenario-level emotional brewing (Macro-Contextual Level) followed by utterance-level acoustic generation (Micro-Performance Level). Although trained independently using a decoupled approach, these stages are integrated during inference, enabling macro-level emotional context to guide micro-level acoustic synthesis. To prevent character-specific information leakage, we employ an identity-masking retrieval mechanism that masks the target speaker's acoustic sentiment vectors during indexing and retrieval.
To ensure evaluation fairness and reproducibility, the dynamic RAG database is cleared between test scenarios. High-quality samples are only cached temporarily within the current scene and never written to the global database, ensuring that the test sequence does not affect evaluation scores.

\noindent \textbf{Macro-Contextual Level.} During inference, the EmotionGateformer models scenario-level emotional brewing by analyzing visual frames and scripts. First, the Director agent's textual $Arc[t]$ is vectorized into $D_t$ to retrieve the top-$K$ reference acoustic sentiments $A_{ref}$ via cosine similarity. Next, facial expressions $F_t$, environment $E_t$, textual sentiment $T_t$, and guidance $D_t$ are projected into a unified 512-D space. A dynamic query $Q_{dyn}$ is constructed by concatenating the projected features $[F'_t; T'_t; D'_t]$. To integrate retrieved experience, $Q_{dyn}$ performs multi-head cross-attention over $A_{ref}$, yielding the fused reference $R_{fused}$ (Eq.~\eqref{eq:rfused}):
\begin{equation}
\footnotesize
R_{fused} = \mathrm{Softmax}\left(\frac{Q_{dyn} (W_k A_{ref})^\top}{\sqrt{d_{model}}}\right) W_v A_{ref} + Q_{dyn}.
\label{eq:rfused}
\end{equation}
After early fusion, a dual-stream architecture separates temporal context from local features: a Temporal Encoder processes sequential modalities and speaker features $S_t$ for global emotional tone, stabilized by a Speaker Bias Generator. Concurrently, a Feature Encoder processes local modalities and $R_{fused}$ at step $t$. A Gate Fusion mechanism adaptively combines the temporal stream $H_{temp}$ and feature stream $H_{feat}$ to update the memory state:
\begin{equation}
\footnotesize
M_t = g \odot H_{temp} + (1 - g) \odot H_{feat}.
\label{eq:gate}
\end{equation}
where $g = \sigma(W_{temp} H_{temp} + W_{feat} H_{feat})$. Finally, a Transformer decoder autoregressively predicts the 1280-D emotion vector $G_t$, using prior predictions as feedback to ensure dramatic coherence.

During training, we optimize the model using a multi-objective loss over the intermediate 1280-D acoustic sentiment representations. The Huber loss $L_{huber}$ minimizes point-wise discrepancies between generated ($G_t$) and ground-truth ($GT_t$) vectors with a noise-limiting threshold $\delta = 1$:
\begin{equation}
\footnotesize
L_{huber} = \frac{1}{|\mathcal{S}| \cdot D} \sum_{t \in \mathcal{S}} \begin{cases} 
\frac{1}{2}(G_t - GT_t)^2, & \text{if } |G_t - GT_t| \le \delta \\ 
\delta(|G_t - GT_t| - \frac{1}{2}\delta), & \text{otherwise} 
\end{cases}
\label{eq:huber}
\end{equation}
To capture the global emotional atmosphere, the CCC loss $L_{ccc}$ aligns the prosodic dynamic range across intermediate vectors:
\begin{equation}
\footnotesize
L_{ccc} = 1 - \text{CCC}(G_t, GT_t).
\label{eq:ccc}
\end{equation}
To prevent inter-character emotional bleeding, the Delta loss $L_{delta}$ penalizes temporal inconsistencies between consecutive intermediate vectors for each speaker:
\begin{equation}
\footnotesize
L_{delta} = \frac{1}{|\mathcal{S}_{trans}| \cdot D} \sum_{t \in \mathcal{S}_{trans}} \left\| \Delta G_t - \Delta GT_t \right\|_2^2 .
\label{eq:delta}
\end{equation}
where $\Delta G_t = G_t - G_{t_{prev}}$ and $\Delta GT_t = GT_t - GT_{t_{prev}}$.

The total loss $L_{total}$ combines these objectives (Eq.~\eqref{eq:total}):
\begin{equation}
\footnotesize
L_{total} = \lambda_{h} L_{huber} + \lambda_{c} L_{ccc} + \lambda_{d} L_{delta}.
\label{eq:total}
\end{equation}
where $\lambda_{h}=1.0$, $\lambda_{c}=1.0$, and $\lambda_{d}=3.0$. A larger $\lambda_{d}$ strictly penalizes emotional bleeding to maintain sharp character boundaries. Note that $L_{ccc}$ and $L_{delta}$ supervise the intermediate 1280-D vectors, whereas SEACCC and SECT are computed downstream on synthesized audio waveforms via MERALION-SER during evaluation.

\noindent \textbf{Micro-Performance Level.} For speech synthesis, the Actor agent adopts ProDubber \cite{zhang2025prosody} as its backbone to convert the generated emotion vector, along with facial affect, speaker, and environment vectors, into acoustic waveforms. Utilizing ProDubber's alignment mechanism, the framework leverages dual Facial and Emotion duration predictors to ensure rhythmic precision and high-quality audio-visual synchronization.

\subsection{Reviewer-Led Performance Evolution}
To simulate a professional review-redo workflow, we introduce a Reviewer agent powered by SQ-LLM \cite{wang2025speechllm} (see Figure~\ref{fig:framework}, top-right). For the initial synthesis, the Reviewer performs Speech Quality Assessment (SQA) to output multi-dimensional diagnostic scores. For subsequent iterations (Redo stage), the agent conducts Speech Quality Comparison (SQC) against previous results and generates Speech Quality Improvement Suggestions (SQI) for expressive refinement. This feedback package (SQA, SQC, SQI) is sent to the Director to calculate a final performance score. If the comprehensive score meets the quality threshold, the sample is cached into the scene buffer for continuous knowledge accumulation. Crucially, to prevent emotional ``mode collapse''---where an initially safe but emotionally flat sample skews subsequent retrievals within a scenario---the SQA explicitly evaluates the dynamic expressive range. This strict gating ensures that only emotionally rich samples are archived. Otherwise, the Reviewer provides SQA, SQC, and SQI feedback directly to the Director agent to guide textual arc revisions. This updated arc is re-vectorized into a guidance vector $D_t$, altering the cross-attention over references within the Actor's EmotionGateformer. Consequently, the generated emotion vector $G_t$ is adjusted, steering ProDubber's acoustic backbone to manifest expressive refinements without parameter updates. During inference, this refinement loop operates under strict zero-shot conditions without access to any ground-truth target labels or VAD annotations.

\subsection{Proposed Scenario-Level Metrics} 
To formally quantify the quality of scenario-level dubbing, we propose two novel objective evaluation metrics: Scene Emotion Arc Average CCC (\textit{SEACCC}) and Speaker Emotion Continuity Trajectory (\textit{SECT}). 
For \textit{SEACCC}, the global emotional consistency is evaluated via the average Concordance Correlation Coefficient (CCC) of Valence, Arousal, and Dominance (VAD) trajectories between the predicted and ground-truth emotional arcs.
For \textit{SECT}, we measure the alignment of emotional changes (deltas) between consecutive utterances for each independent speaker. Formally, SECT is defined as the Mean Squared Error (MSE) of emotional changes as expressed in Eq.~\eqref{eq:sect_metric}:
\begin{equation}
\footnotesize
\label{eq:sect_metric}
\text{SECT} = \frac{1}{|\mathcal{T}|\cdot D} \sum_{(b,t) \in \mathcal{T}} \left\| \Delta \mathbf{E}_{\text{pred}}^{(b,t)} - \Delta \mathbf{E}_{\text{gt}}^{(b,t)} \right\|_2^2 ,
\end{equation}
where $\Delta \mathbf{E}^{(b,t)} = \mathbf{E}^{(b,t)} - \mathbf{E}^{(b,\tau(b,t))}$ represents the VAD emotional shift for a specific speaker in scenario $b$ between the current utterance $t$ and their preceding utterance $\tau(b,t)$. Here, $D=3$ denotes the VAD dimensions, and $|\mathcal{T}|$ is the total number of speaker-specific transitions (speakers with fewer than two turns in a scenario have no valid transitions and are excluded).

\section{Experiments}
\subsection{Implementation Details}
In our experiments, video frames are sampled at 25 FPS, and audio is resampled to 24 kHz (80-band mel-spectrograms with FFT 2048, hop 300, and window 1200). The Actor agent's EmotionGateformer projects emotion features to 512-D and speaker embeddings to 192-D, outputting a 1280-D emotion vector that feeds into the ProDubber \cite{zhang2025prosody} backbone. Optimization is performed using the Adam optimizer ($\beta_1=0.9, \beta_2=0.98, \epsilon=10^{-9}$, learning rate $10^{-4}$) in PyTorch on an RTX 4090 GPU, with the Director called via API and the Reviewer deployed locally. During refinement, the quality threshold starts at 4.5 and decreases by 0.5 after three failed attempts; samples scoring $\ge 4.5$ are cached in the scene buffer. All baselines are retrained on our DAR-Animation dataset, and their single-utterance outputs are concatenated for evaluation.

\subsection{Evaluation Metrics}
\textbf{Objective Metrics}.
(1) Emotion Accuracy (\textit{EMO-ACC}): Percentage of correctly predicted emotional categories using a pre-trained speech emotion recognition model \cite{sailor2025merlion}.
(2) Word Error Rate (\textit{WER}): Pronunciation accuracy assessed via an ASR model such as Whisper \cite{whisper_2023}.
(3) Speaker Encoder Cosine Similarity (\textit{SECS}): Cosine similarity between synthesized speech and reference timbre in speaker embedding space \cite{casanova2021sc,casanova2022yourtts}.
(4) Mel Cepstral Distortion with Dynamic Time Warping weighted by Speech Length (\textit{MCD-DTW-SL}): Evaluates spectral distortion while explicitly measuring the quality of temporal alignment and speech duration
 \cite{v2c_2022}.
(5) Scene Emotion Arc Average CCC (\textit{SEACCC}): Measures global emotional consistency by evaluating the alignment between predicted and ground-truth scenario-level emotional arcs \cite{naini25_interspeech}.
(6) Speaker Emotion Continuity Trajectory (\textit{SECT}): Quantifies the naturalness of speaker-specific emotional progression and transitions across consecutive utterances.

\noindent \textbf{Subjective Metrics}.
We conducted a Mean Opinion Score \cite{shen2018natural,ren2021fastspeech2,Liu2024Gecss} test with 20 trained raters to evaluate 10 randomly selected generated scenarios (comprising approximately 500 individual utterances). Raters scored the samples on a 1--5 scale based on the following dimensions:
(1) \textit{MOS-DE} \cite{liu2025authentic}: Evaluates the emotional alignment between each synthesized audio segment and its corresponding visual performance.
(2) \textit{MOS-GEC}: Measures the global coherence of emotional expression throughout the entire scenario, focusing on whether the affective arc aligns with the narrative.
(3) \textit{MOS-ETN}: Assesses the naturalness of emotional transitions between consecutive utterances specifically for the same speaker.

\subsection{Comparison with SOTA}
We compare DAR-Dub against four representative SOTA methods in Table~\ref{tab:sota_comparison}, as recent concurrent works such as \cite{zheng2025mmmovie,cong2025flowdubber,ngudiflowdubber} lack public implementations. We also report our static base model (Ours w/o Reviewer) to isolate the feedback loop's impact, where the RAG mechanism is strictly static. Objective results show that even in this static setting, our base model achieves a superior EMO-ACC of 49.62\%, outperforming all baselines. With the Reviewer and dynamic RAG updates, the full DAR-Dub reaches 52.53\%, demonstrating its ability to rectify emotional deviations through iterative refinement. Although ProDubber slightly leads in MCD-DTW-SL, DAR-Dub significantly excels in emotional metrics (SEACCC, SECT), indicating that our framework prioritizes scenario-level affective fidelity over rigid spectral alignment. Subjectively, DAR-Dub receives the highest MOS-GEC and MOS-ETN scores, confirming its excellence in maintaining long-term emotional consistency and crafting coherent affective arcs.

\begin{table*}[t]
  \centering
  \resizebox{\textwidth}{!}{ 
    \begin{tabular}{l ccc c cc ccc} 
      \toprule
      Methods & 
      EMO-ACC ($\uparrow$) & 
      WER ($\downarrow$) & 
      SECS ($\uparrow$) & 
      MCD-DTW-SL ($\downarrow$) & 
      SEACCC ($\uparrow$) & 
      SECT ($\downarrow$) & 
      MOS-DE ($\uparrow$) & 
      MOS-GEC ($\uparrow$) & 
      MOS-ETN ($\uparrow$) \\
      \midrule
      Ground-Truth & 98.81 & 20.31 & 100.0 & 0.00 & 1.000 & 0.000 & 4.25$\pm$0.06 & 4.36$\pm$0.05 & 4.31$\pm$0.06 \\
      \midrule
      HPMDubbing \cite{cong2023learning} & 42.21 & 110.32 & 31.45 & 14.53 & 0.217 & 0.051 & 3.21$\pm$0.13 & 3.19$\pm$0.14 & 3.11$\pm$0.15 \\
      StyleDubber \cite{cong2024styledubber} & 44.63 & 40.81 & 74.53 & 9.84 & 0.518 & 0.046 & 3.63$\pm$0.11 & 3.54$\pm$0.12 & 3.44$\pm$0.11 \\
      ProDubber \cite{zhang2025prosody} & 46.58 & 29.31 & 79.64 & \textbf{9.23} & 0.574 & 0.037 & 3.79$\pm$0.09 & 3.83$\pm$0.09 & 3.64$\pm$0.10 \\
      AuthenticDubber \cite{liu2025authentic} & 47.37 & 30.52 & 81.37 & 10.21 & 0.692 & 0.039 & 3.73$\pm$0.10 & 3.85$\pm$0.08 & 3.78$\pm$0.09 \\
      \midrule
      \rowcolor{ourblue} Ours (w/o Reviewer) & 49.62 & 27.15 & 80.44 & 10.01 & 0.714 & 0.027 & 3.84$\pm$0.09 & 3.88$\pm$0.08 & 3.81$\pm$0.09 \\
      \rowcolor{ourblue} Ours & \textbf{52.53} & \textbf{24.31} & \textbf{83.51} & 9.73 & \textbf{0.752} & \textbf{0.023} & \textbf{3.97$\pm$0.08} & \textbf{4.02$\pm$0.07} & \textbf{3.94$\pm$0.08} \\
      \bottomrule
    \end{tabular}
  }
     \caption{Comparison of objective and subjective performance on the DAR-Animation Dataset. (Bold: best; $\uparrow$ ($\downarrow$) indicates higher (lower) is better; subjective scores with 95\% confidence interval.)}
  \label{tab:sota_comparison}
\end{table*}
\begin{table}[htbp]
  \centering
  \resizebox{\columnwidth}{!}{
    \begin{tabular}{l ccccc}
      \toprule
      Methods & EMO-ACC ($\uparrow$) & SEACCC ($\uparrow$) & SECT ($\downarrow$) & MOS-GEC ($\uparrow$) & MOS-ETN ($\uparrow$) \\
      \midrule
      \rowcolor{ourblue} w/o Reviewer Agent & 49.62 & 0.714 & 0.027 & 3.88$\pm$0.08 & 3.81$\pm$0.09 \\
      \midrule
      w/o Director Guidance & 47.35 & 0.675 & 0.033 & 3.76$\pm$0.10 & 3.69$\pm$0.11 \\
      w/o Environment Atmosphere & 49.32 & 0.711 & 0.028 & 3.84$\pm$0.09 & 3.79$\pm$0.10 \\
      w/o Face Affect & 47.64 & 0.708 & 0.029 & 3.86$\pm$0.08 & 3.78$\pm$0.09 \\
      w/o Textual Sentiment & 48.95 & 0.710 & 0.028 & 3.87$\pm$0.08 & 3.80$\pm$0.09 \\
      w/o EmoVA Face Affect & 46.10 & 0.702 & 0.032 & 3.85$\pm$0.09 & 3.72$\pm$0.10 \\
      w/o Speaker Embedding & 48.62 & 0.685 & 0.041 & 3.81$\pm$0.10 & 3.65$\pm$0.09 \\
      w/o Ref Acoustic Sentiment & 48.50 & 0.695 & 0.030 & 3.78$\pm$0.09 & 3.76$\pm$0.10 \\
      \bottomrule
    \end{tabular}
  }
   \caption{Ablation study on Multimodal Guidance.}
  \label{tab:ablation}
\end{table}
\begin{table}[htbp]
  \centering
  \resizebox{\columnwidth}{!}{
    \begin{tabular}{l ccccc}
      \toprule
      Methods & EMO-ACC ($\uparrow$) & SEACCC ($\uparrow$) & SECT ($\downarrow$) & MOS-GEC ($\uparrow$) & MOS-ETN ($\uparrow$) \\
      \midrule
     \rowcolor{ourblue}  w/o Reviewer Agent & 49.62 & 0.714 & 0.027 & 3.88$\pm$0.08 & 3.81$\pm$0.09 \\
      \midrule
      w/o Temporal Encoder & 48.95 & 0.682 & 0.035 & 3.78$\pm$0.10 & 3.71$\pm$0.11 \\
      w/o Feature Encoder & 47.52 & 0.708 & 0.029 & 3.84$\pm$0.09 & 3.75$\pm$0.10 \\
      w/o Gate Fusion & 48.80 & 0.705 & 0.031 & 3.79$\pm$0.09 & 3.70$\pm$0.10 \\
      w/o Emotion Duration & 47.10 & 0.692 & 0.035 & 3.70$\pm$0.11 & 3.72$\pm$0.12 \\
      \bottomrule
    \end{tabular}
  }
  \caption{Ablation study on Architectural Components.}
  \label{tab:ablation_architecture}
\end{table}

\subsection{Ablations}
We evaluate each component across two dimensions---vector-level multimodal guidance (Table~\ref{tab:ablation}) and architectural design (Table~\ref{tab:ablation_architecture})—on the non-iterative base model to isolate feature contributions from feedback compensation. First, neutralizing Director Guidance ($D_t$), Environment Atmosphere ($E_t$), Face Affect ($F_t$), and Textual Sentiment ($T_t$) with neutral placeholders leads to consistent performance drops. Particularly, removing $D_t$ degrades global emotional consistency (SEACCC, MOS). Replacing frame-level face features ($F_{VA}$) with their temporal average drops EMO-ACC to 46.10\% and reduces MOS-ETN, highlighting the importance of instantaneous facial dynamics. Furthermore, removing the Speaker Embedding ($S_t$) similarity bias degrades performance (SEACCC drops to 0.685, SECT increases to 0.041), supporting the role of speaker-aware conditioning for inter-character emotional dependencies. Disabling reference acoustic sentiment ($A_{ref}$) retrieval also causes notable degradation, demonstrating that external sentiment prior enhances dramatic depth.

To evaluate our dual-stream architecture, we ablate its core computational components (Table~\ref{tab:ablation_architecture}). Removing the Temporal Encoder (no temporal self-attention) drops SEACCC to 0.682, confirming the need to model long-term emotional trajectories. Replacing the Feature Encoder's cross-modal attention with average pooling drops EMO-ACC to 47.52\%, showing that structured cross-modal interaction is vital for affective rendering. Substituting the adaptive Gate Fusion mechanism with direct summation degrades MOS-ETN to 3.70, proving that gated fusion balances temporal continuity with local features. Finally, replacing the emotional duration predictor with a text-only predictor increases SECT to 0.035, verifying that our duration predictor serves as a crucial surrogate for visual cues to maintain rhythmic alignment.

\subsection{Qualitative Analysis}
\begin{figure}[t]
  \centering
  \includegraphics[width=\linewidth]{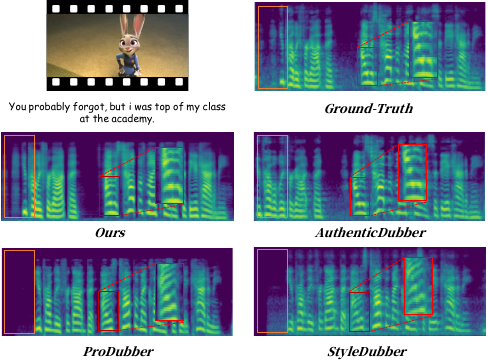} 
  \caption{Comparison of ground-truth and synthesized mel-spectrograms.}
  \label{fig:mel_qualitative}
\end{figure}

Figure~\ref{fig:mel_qualitative} visualizes the mel-spectrograms of the ground-truth and synthesized speech, highlighting regions where baselines struggle with acoustic fidelity and temporal synchronization. Specifically, the orange boxes denote temporal gaps, where DAR-Dub generates well-aligned natural breathing pauses matching the visual cues, avoiding the energy smearing and slurred transitions of baselines. The red zoomed-in regions highlight pronunciation details; here, DAR-Dub exhibits distinct formant structures and clear high-frequency spectral distribution for accurate transient consonant articulation (e.g., fricatives and plosives). In contrast, the baselines display blurred and over-smoothed contours, indicating muffled pronunciation. These results demonstrate that DAR-Dub excels in both prosody alignment and pronunciation quality.

\subsection{Impact of Guidance Strategies}
To assess the impact of the cross-modal guidance strategy, we compare the Director Arc with Naive Guidance, which uses discrete emotion labels, and with No Guidance. All evaluations are conducted on the non-iterative static base model to eliminate the compensatory effects of dynamic RAG caching. As shown in Table~\ref{tab:guidance_strategy}, the Director Arc achieves the highest quantitative SEACCC of 0.714 and MOS-GEC of 3.88, demonstrating the best overall empirical performance among the tested strategies. These results underscore that high-level scenario guidance is indispensable for maintaining global emotional consistency and ensuring coherent emotional trajectories across the entire multi-speaker scenario, whereas isolated discrete labels fail to achieve this effect.

\begin{figure}[t]
  \centering
  \includegraphics[width=0.9\linewidth]{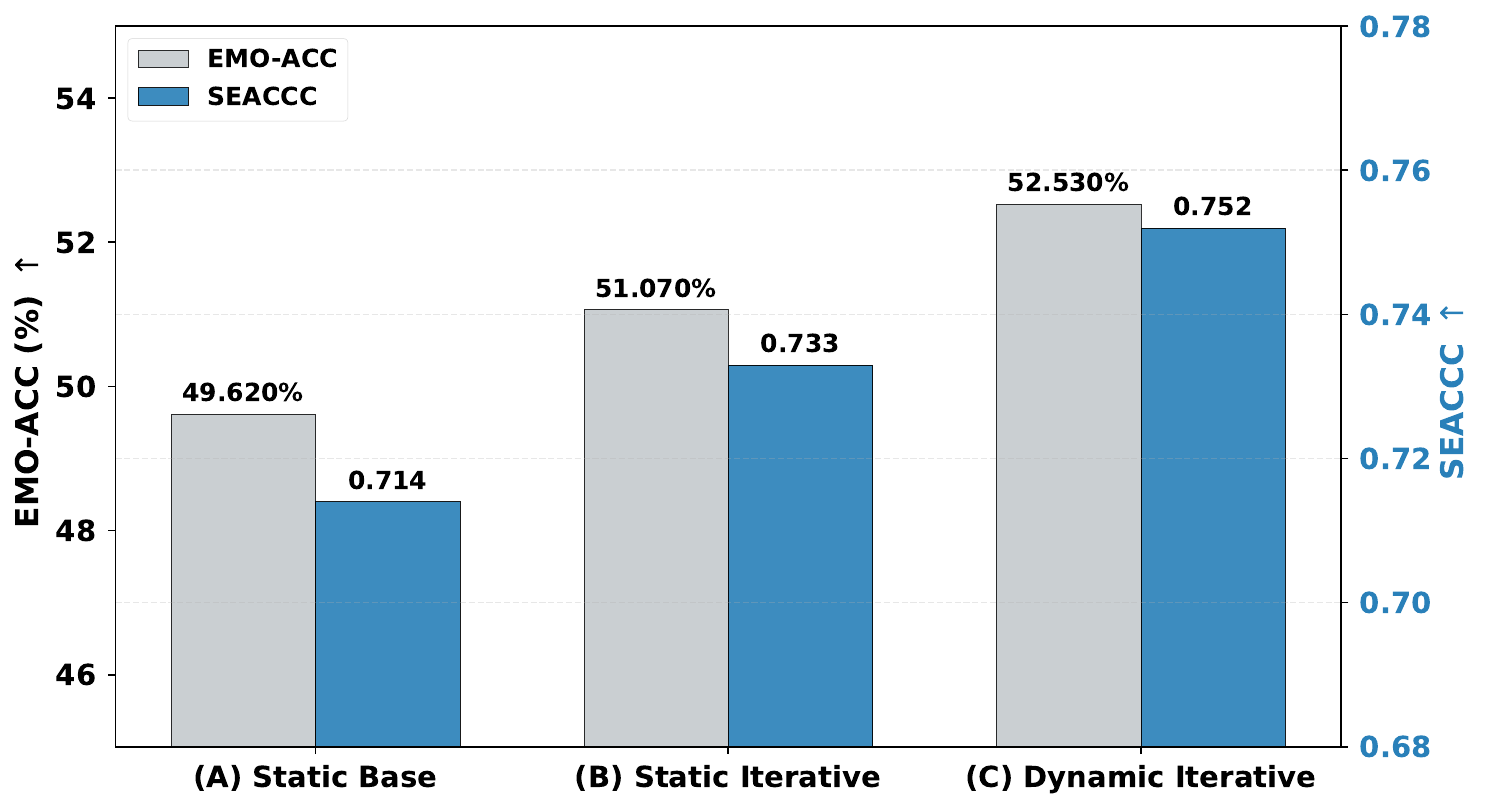} 
  \caption{Comparison of static and dynamic iterative.}
  \label{fig:static_dynamic}
\end{figure}

\begin{table}[t]
  \centering
  \resizebox{\columnwidth}{!}{
    \begin{tabular}{l ccc}
      \toprule
      Methods & SEACCC ($\uparrow$) & SECT ($\downarrow$) & MOS-GEC ($\uparrow$) \\
      \midrule
      No Guidance  & 0.675 & 0.033 & 3.76$\pm$0.10 \\
      Naive Guidance  & 0.694 & 0.031 & 3.81$\pm$0.13 \\
      \rowcolor{ourblue} Ours (Director Arc) & \textbf{0.714} &\textbf{0.027} & \textbf{3.88$\pm$0.08} \\
      \bottomrule
    \end{tabular}
  }
   \caption{Comparison of guidance strategies.}
  \label{tab:guidance_strategy}
\end{table}

\subsection{Evaluation of Static and Dynamic Strategies}
To decouple the contributions of iterative feedback and database expansion, we compare three configurations: (A) Static Base without iteration, (B) Static Iterative with Reviewer but no database update, and (C) Dynamic Iterative representing the full model. As shown in Figure~\ref{fig:static_dynamic}, the transition from A to B yields a significant leap, with EMO-ACC and SEACCC rising from 49.62\% and 0.714 to 51.07\% and 0.733, respectively. Since both settings utilize an identical static database, this improvement is purely attributable to Reviewer expert guidance. Furthermore, configuration C reaches peak performances of 52.53\% and 0.752, further validating the incremental value of iterative knowledge accumulation. This confirms that while the Reviewer ensures immediate emotional correction, dynamic RAG further optimizes long-term consistency through experience accumulation.

\subsection{Reviewer-Human Alignment Analysis}
\begin{figure}[t]
  \centering
  \includegraphics[width=\linewidth]{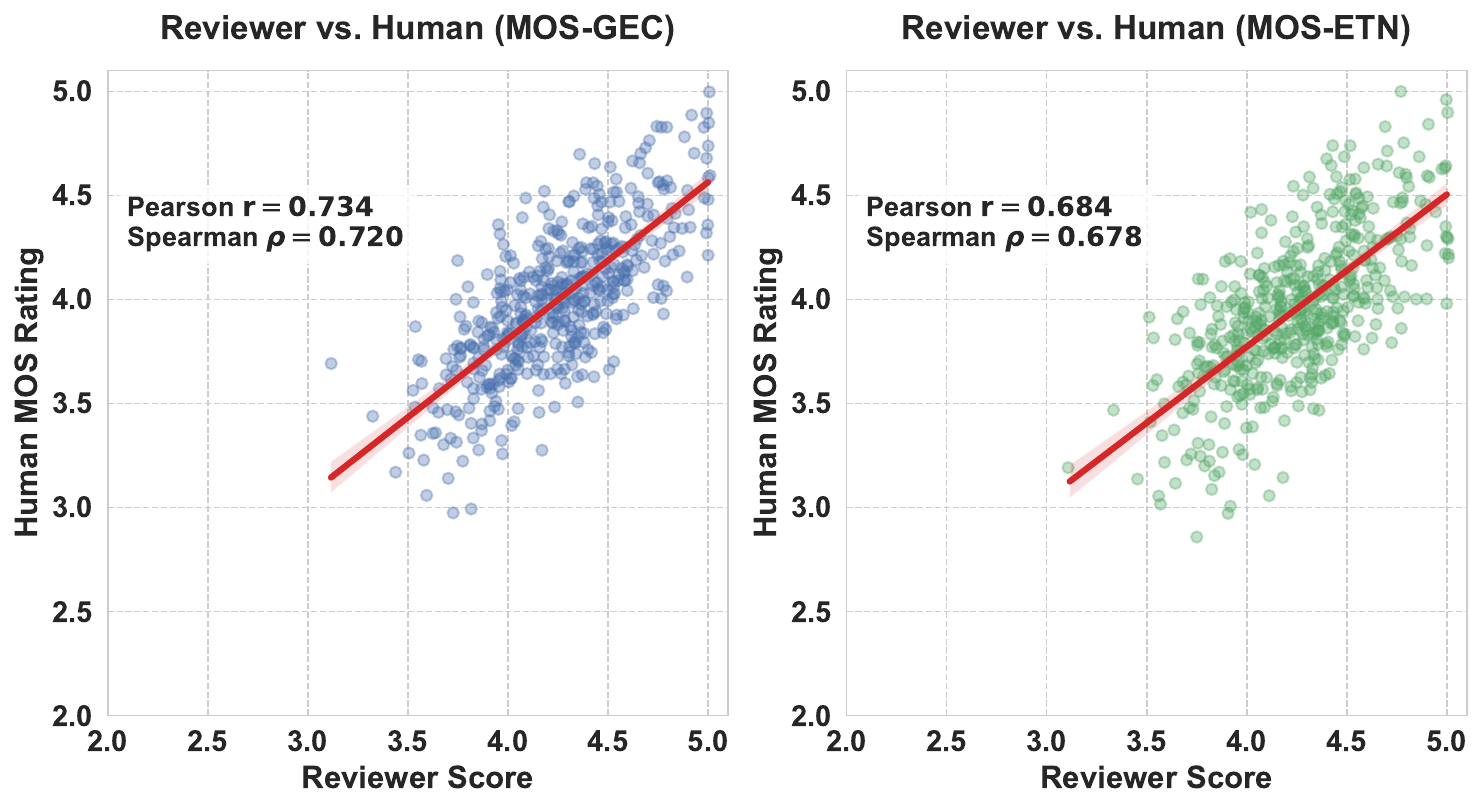} 
  \caption{Correlation between reviewer scores and human MOS-GEC (left) and MOS-ETN (right).}
  \label{fig:reviewer_correlation}
\end{figure}

To validate the reliability of the Reviewer agent as an automated evaluation proxy, we conduct a correlation analysis between its internal scores and subjective ratings. This analysis is performed on the entire set of approximately 500 independent utterances evaluated directly without scenario-score replication. Specifically, we align the feedback scores assigned by the Reviewer during inference with the corresponding human MOS-GEC and MOS-ETN ratings. 
As shown in Figure~\ref{fig:reviewer_correlation}, the Reviewer agent achieves Pearson $r=0.734$ ($p<0.001$, Spearman $\rho=0.720$) for MOS-GEC and $r=0.684$ ($p<0.001$, Spearman $\rho=0.678$) for MOS-ETN ratings. Furthermore, it achieves a 79.2\% pairwise preference agreement with human experts, confirming that the Reviewer's assessment is highly consistent with human professional judgment and effectively guides the iterative refinement loop.

\begin{table}[h]
  \centering
  \resizebox{\columnwidth}{!}{ 
    \begin{tabular}{lcc}
      \toprule
      Method & LSE-C ($\uparrow$) & LSE-D ($\downarrow$) \\
      \midrule
      Ground Truth                 & 7.94 & 6.53 \\
      StyleDubber \cite{cong2024styledubber}       & 5.32 & 8.54 \\
      ProDubber \cite{zhang2025prosody}        & 5.08 & 8.92 \\
      Authentic-Dubber \cite{liu2025authentic} & 5.92 & 7.68 \\
     \rowcolor{ourblue} Ours (w/o Reviewer)          & 5.78 & 8.12 \\
     \rowcolor{ourblue} Ours                         & \textbf{6.82} & \textbf{6.91} \\
      \bottomrule
    \end{tabular}
  }
   \caption{Comparison of Lip-Sync Metrics.}
  \label{tab:lip_sync_metrics}
\end{table}

\subsection{Lip-Synchronization Analysis}
To evaluate audio-visual synchronization quality, we report the Lip-Sync Error Confidence (LSE-C) and Distance (LSE-D) using SyncNet~\cite{chung2016out} on the DAR-Animation test set, strictly filtering out non-face segments to ensure validity. As shown in Table~\ref{tab:lip_sync_metrics}, by leveraging the EmotionGateformer to fuse micro-expressions ($F_t$) and environmental context ($E_t$) to modulate global prosody, combined with the Reviewer agent's iterative refinement of speech rate and rhythmic naturalness, our framework successfully overcomes misalignment errors. Consequently, while our base model (Ours w/o Reviewer) achieves an LSE-C of 5.78, the full DAR-Dub framework pushes LSE-C to a state-of-the-art 6.82 and reduces LSE-D to 6.91, validating its superior lip-sync performance.

\section{Conclusion and Limitation}
In this paper, we introduced DAR-Dub, a multi-agent framework for scenario-level movie dubbing. By simulating a Director-Actor-Reviewer loop, our approach captures emotional trajectories and character emotional interactions. The EmotionGateformer module connects macro-level planning with micro-level execution, while a dynamic RAG database enables continuous knowledge accumulation. Experiments on the DAR-Animation dataset show that DAR-Dub improves emotional consistency and naturalness compared to existing methods. 
Although our method is effective for animation with explicit and vivid emotions, future work will extend the framework to live-action cinema with subtler, multi-layered acting intentions. We will release our pre-extracted features, scripts, and code for academic research.

\bibliography{aaai2027}

\appendix
\renewcommand{\thesection}{Appendix \Alph{section}.}
\renewcommand{\thesubsection}{\Alph{section}.\arabic{subsection}}

\section{Dataset Details}
To overcome the limitations of isolated utterance-level datasets and enable scenario-level iterative modeling, we introduce the DAR-Animation Dataset. By integrating the 26 original movies from the V2C-Animation benchmark with 74 newly collected feature films, we construct a comprehensive 100-movie corpus of approximately 120 hours, containing 109,632 utterances organized into about 2,400 scenarios. To rigorously address potential data leakage and ensure a fair evaluation of true zero-shot generalization, this combined pool of 100 movies is partitioned at the movie level, strictly following Movie-disjoint and Character-disjoint principles. Specifically, the 100 movies are randomly allocated into 60\% for training, 10\% for validation, and 30\% for testing, completely guaranteeing that no cinematic environments, acoustic atmospheres, or speaker identities overlap between these disjoint subsets.

To ensure a vast spectrum of emotional diversity, inter-character interaction dynamics, and complex scenario-level dramatic transitions, the 100 animated films were carefully curated from industry-leading studios, including Disney, Pixar, DreamWorks, Illumination, Sony Pictures Animation, and Blue Sky Studios. All video materials were legally acquired through authorized digital distribution platforms, primarily Amazon Video and Disney+, ensuring high-fidelity audiovisual quality for scenario-level modeling. The complete list of the 100 movies is as follows: \textit{The Boss Baby}, \textit{The Boss Baby 2}, \textit{Brave}, \textit{Cloudy with a Chance of Meatballs}, \textit{Cloudy with a Chance of Meatballs 2}, \textit{Coco}, \textit{The Croods}, \textit{The Croods 2}, \textit{How to Train Your Dragon}, \textit{How to Train Your Dragon 2}, \textit{How to Train Your Dragon 3}, \textit{Frozen}, \textit{Frozen II}, \textit{The Incredibles}, \textit{Incredibles 2}, \textit{Inside Out}, \textit{Inside Out 2}, \textit{Meet the Robinsons}, \textit{Moana}, \textit{Wreck-It Ralph}, \textit{Ralph Breaks the Internet}, \textit{Tangled}, \textit{Tinker Bell}, \textit{Tinker Bell and the Lost Treasure}, \textit{Tinker Bell and the Great Fairy Rescue}, \textit{Toy Story}, \textit{Toy Story 2}, \textit{Toy Story 3}, \textit{Toy Story 4}, \textit{Up}, \textit{Zootopia}, \textit{Abominable}, \textit{Sing}, \textit{Sing 2}, \textit{Despicable Me}, \textit{Despicable Me 2}, \textit{Despicable Me 3}, \textit{Despicable Me 4}, \textit{The Secret Life of Pets}, \textit{The Secret Life of Pets 2}, \textit{Antz}, \textit{Bee Movie}, \textit{Big Hero 6}, \textit{Bolt}, \textit{A Bug's Life}, \textit{Captain Underpants: The First Epic Movie}, \textit{Cars}, \textit{Cars 2}, \textit{Cars 3}, \textit{Chicken Little}, \textit{Elemental}, \textit{Encanto}, \textit{Finding Dory}, \textit{Finding Nemo}, \textit{Flushed Away}, \textit{Home}, \textit{Kung Fu Panda}, \textit{Kung Fu Panda 2}, \textit{Kung Fu Panda 3}, \textit{Kung Fu Panda 4}, \textit{Lightyear}, \textit{Luca}, \textit{Madagascar}, \textit{Madagascar: Escape 2 Africa}, \textit{Madagascar 3: Europe's Most Wanted}, \textit{Penguins of Madagascar}, \textit{Megamind}, \textit{Monsters Inc}, \textit{Monsters University}, \textit{Monsters vs. Aliens}, \textit{Mr. Peabody \& Sherman}, \textit{Onward}, \textit{Over the Hedge}, \textit{Puss in Boots}, \textit{Puss in Boots: The Last Wish}, \textit{Ratatouille}, \textit{Raya and the Last Dragon}, \textit{Rise of the Guardians}, \textit{Shark Tale}, \textit{Shrek}, \textit{Shrek 2}, \textit{Shrek the Third}, \textit{Shrek Forever After}, \textit{Soul}, \textit{The Bad Guys}, \textit{The Good Dinosaur}, \textit{Trolls}, \textit{Trolls World Tour}, \textit{Turbo}, \textit{Turning Red}, \textit{Minions}, \textit{Minions: The Rise of Gru}, \textit{The Mitchells vs. the Machines}, \textit{Wish}, \textit{Strange World}, \textit{Migration}, \textit{Spies in Disguise}, \textit{Ferdinand}, \textit{Epic}, \textit{Smallfoot}.

\subsection{DAR-Animation Dataset Partitioning Details}
To guarantee strict zero-shot evaluation and address potential data leakage caused by recurring characters and voice actors across film franchises, the 100 movies in the DAR-Animation Dataset are partitioned following a \textbf{Franchise-Aware Disjoint Protocol}. Entire movie series (e.g., all installments of \textit{Toy Story}, \textit{Despicable Me}, and \textit{How to Train Your Dragon}) are kept whole and assigned exclusively to one specific split.

Table~\ref{tab:dataset_split} presents the exact movie partitioning for Training (60 movies), Validation (10 movies), and Testing (30 movies). This strategy ensures that no character identities, acoustic profiles, or recurring voice roles overlap across the three subsets, enforcing a true zero-shot generalization benchmark.

\begin{figure*}[t]
    \centering
    \includegraphics[width=\linewidth]{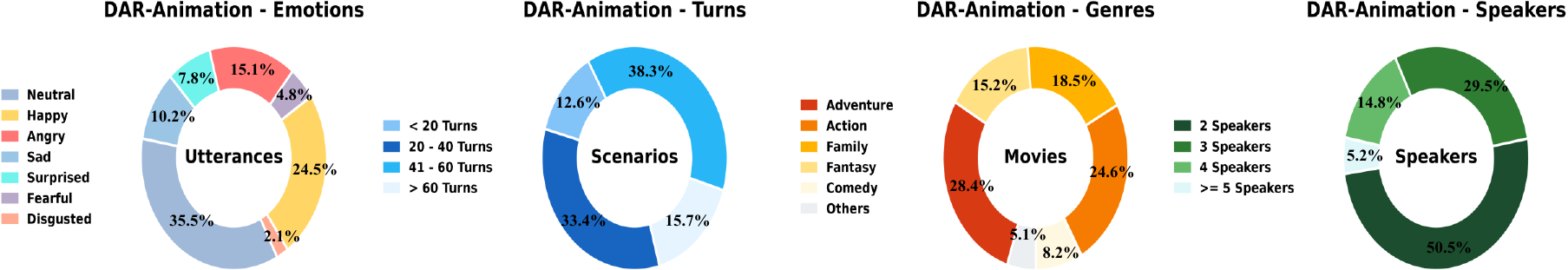}
    \caption{Proportional distribution of the seven categorical emotion labels across the DAR-Animation dataset.}
    \label{fig:emotion_pie}
\end{figure*}

\begin{table*}[htbp]
\centering
\small
\begin{tabular}{|l|p{12.5cm}|}
\hline
\textbf{Split} & \textbf{Movies Included in the Split} \\ \hline
\textbf{Train} & 
\textit{Toy Story}, \textit{Toy Story 2}, \textit{Toy Story 3}, \textit{Toy Story 4}, 
\textit{Despicable Me}, \textit{Despicable Me 2}, \textit{Despicable Me 3}, \textit{Despicable Me 4}, \textit{Minions}, \textit{Minions: The Rise of Gru}, 
\textit{Shrek}, \textit{Shrek 2}, \textit{Shrek the Third}, \textit{Shrek Forever After}, \textit{Puss in Boots}, \textit{Puss in Boots: The Last Wish}, 
\textit{Madagascar}, \textit{Madagascar: Escape 2 Africa}, \textit{Madagascar 3: Europe's Most Wanted}, \textit{Penguins of Madagascar}, 
\textit{Cars}, \textit{Cars 2}, \textit{Cars 3}, 
\textit{Finding Nemo}, \textit{Finding Dory}, 
\textit{Monsters Inc}, \textit{Monsters University}, 
\textit{The Secret Life of Pets}, \textit{The Secret Life of Pets 2}, 
\textit{The Boss Baby}, \textit{The Boss Baby 2}, 
\textit{Cloudy with a Chance of Meatballs}, \textit{Cloudy with a Chance of Meatballs 2}, 
\textit{Tinker Bell}, \textit{Tinker Bell and the Lost Treasure}, \textit{Tinker Bell and the Great Fairy Rescue}, 
\textit{Sing}, \textit{Sing 2}, 
\textit{Trolls}, \textit{Trolls World Tour}, 
\textit{Big Hero 6}, \textit{Bolt}, \textit{A Bug's Life}, \textit{Chicken Little}, \textit{Flushed Away}, \textit{Home}, \textit{Megamind}, \textit{Monsters vs. Aliens}, \textit{Mr. Peabody \& Sherman}, \textit{Over the Hedge}, \textit{Rise of the Guardians}, \textit{Shark Tale}, \textit{Turbo}, \textit{Up}, \textit{Zootopia}, \textit{The Bad Guys}, \textit{The Good Dinosaur}, \textit{Captain Underpants: The First Epic Movie}, \textit{Antz}, \textit{Bee Movie}. 
\textbf{(Total: 60 movies)} \\ \hline

\textbf{Val} & 
\textit{Inside Out}, \textit{Inside Out 2}, 
\textit{The Croods}, \textit{The Croods 2}, 
\textit{Meet the Robinsons}, \textit{Soul}, \textit{The Mitchells vs. the Machines}, \textit{Smallfoot}, \textit{Ferdinand}, \textit{Epic}. 
\textbf{(Total: 10 movies)} \\ \hline

\textbf{Test} & 
\textit{How to Train Your Dragon}, \textit{How to Train Your Dragon 2}, \textit{How to Train Your Dragon 3}, 
\textit{Frozen}, \textit{Frozen II}, 
\textit{Kung Fu Panda}, \textit{Kung Fu Panda 2}, \textit{Kung Fu Panda 3}, \textit{Kung Fu Panda 4}, 
\textit{The Incredibles}, \textit{Incredibles 2}, 
\textit{Wreck-It Ralph}, \textit{Ralph Breaks the Internet}, 
\textit{Coco}, \textit{Brave}, \textit{Moana}, \textit{Tangled}, \textit{Elemental}, \textit{Encanto}, \textit{Lightyear}, \textit{Luca}, \textit{Onward}, \textit{Ratatouille}, \textit{Raya and the Last Dragon}, \textit{Turning Red}, \textit{Wish}, \textit{Strange World}, \textit{Migration}, \textit{Spies in Disguise}, \textit{Abominable}. 
\textbf{(Total: 30 movies)} \\ \hline
\end{tabular}
\caption{Detailed Franchise-Aware Partitioning of the 100 Movies in DAR-Animation Dataset (60\% Train, 10\% Val, 30\% Test).}
\label{tab:dataset_split}
\end{table*}

\subsection{Open-Source Declaration and Ethical Disclaimer}
The dataset is constructed strictly for non-commercial academic research. To uphold intellectual property rights while ensuring full scientific reproducibility, we  refrain from distributing raw copyrighted video files. Instead, we provide the research community with a comprehensive suite of pre-extracted multimodal features and automated construction scripts to facilitate future academic inquiry. Researchers utilize these provided scripts to automatically process their locally obtained movie copies into the exact scenario-level formats required by our framework. The dataset construction tools, pre-extracted features, code, and interactive demos are made publicly available at our repository.

\subsection{Dataset Statistics}
To provide a comprehensive view of the DAR-Animation dataset, we present detailed statistical distributions across four key dimensions: categorical emotions, scenario lengths (conversational turns), movie genres, and speaker compositions. Figure~\ref{fig:emotion_pie} illustrates the proportional distribution of these elements.

\textbf{Emotion Distribution (Utterances):} The dataset contains a diverse range of emotional expressions across 109,632 utterances. Neutral utterances form the affective baseline, representing 35.5\% of the total corpus. Happy and Angry utterances follow with 24.5\% and 15.1\%, respectively. The remaining classes comprise Sad (10.2\%), Surprised (7.8\%), Fearful (4.8\%), and Disgusted (2.1\%). This balanced distribution provides adequate coverage of both subtle background tones and high-intensity affective peaks, which are critical for validating scenario-level emotional dubbing.

\textbf{Scenario Lengths (Turns):} The scenario length is measured by the number of conversational turns (utterances) within each scene. Demonstrating a strong emphasis on long-range interactions, the majority of scenarios are densely concentrated around the dataset's overall average of roughly 45.7 utterances. Specifically, scenarios containing 41--60 turns constitute the largest group at 38.3\%, followed by those with 20--40 turns accounting for 33.4\%. Furthermore, extended complex scenarios with over 60 turns make up 15.7\%, while shorter contexts with fewer than 20 turns represent only 12.6\%. Crucially, with over 71.7\% of scenarios concentrated within the 20--60 turn range, randomly sampling 10 scenarios yields a statistical expectation of roughly 450--500 total utterances ($\mu \approx 457$), providing a mathematically rigorous foundation that refutes any potential concerns regarding random sampling bias.

\textbf{Genre Distribution (Movies):} To ensure robust generalization across different cinematic contexts, the 100 movies in the dataset span multiple genres based on their primary cinematic categorization. Adventure is the most prevalent genre at 28.4\%, followed by Action (24.6\%), Family (18.5\%), and Fantasy (15.2\%). Comedy movies make up 8.2\%, while other miscellaneous genres constitute the remaining 5.1\%.

\textbf{Speaker Distribution (Speakers):} Our dataset captures diverse social interaction dynamics within animated scenarios, focusing strictly on multi-speaker interaction scenarios ($\ge 2$ speakers). Interactive dialogues involving 2 speakers form the core subset at 50.5\%, while 3-speaker and 4-speaker scenarios constitute 29.5\% and 14.8\%, respectively. Scenarios involving 5 or more speakers account for the remaining 5.2\%. This multi-speaker composition allows the framework to effectively model complex inter-character conversational tension and dynamic affective dependencies.

\subsection{Dimensional Analysis of Emotion Labels}

To provide a comprehensive understanding of the affective diversity within the DAR-Animation dataset, we detail the dimensional analysis of emotional labels across the corpus. Recognizing that human emotion in cinematic scenarios is highly complex, we provide multi-dimensional emotional annotations for every utterance. This includes discrete categorical labels and continuous Valence, Arousal, and Dominance (VAD) values extracted via MERALION-SER, capturing both macro-level emotional states and subtle, fine-grained affective shifts.

\begin{figure}[t]
    \centering
    \includegraphics[width=0.95\linewidth]{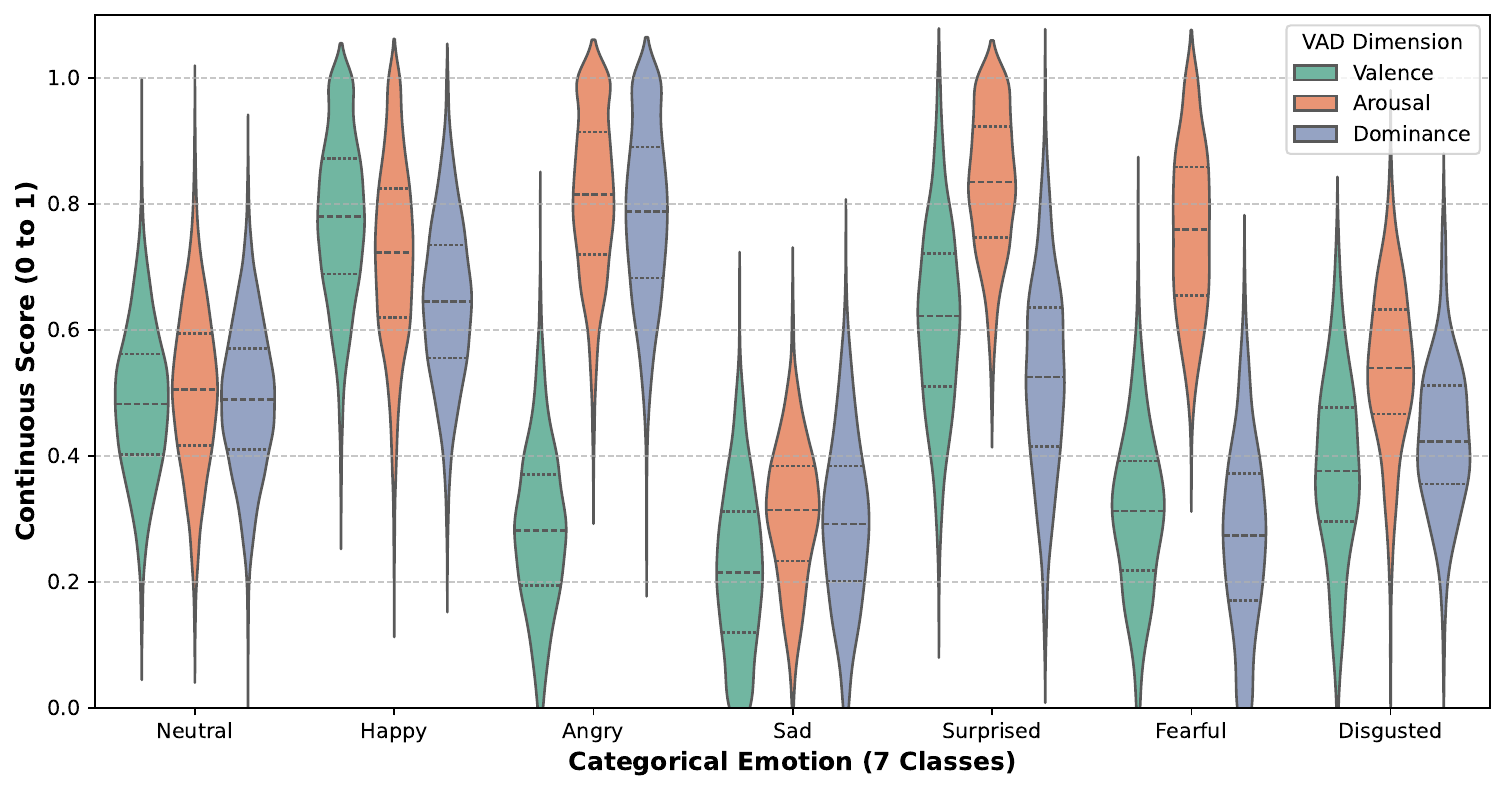}
    \caption{The distribution of continuous Valence, Arousal, and Dominance (VAD) scores across the seven categorical emotions.}
    \label{fig:vad_violin}
\end{figure}

While categorical labels offer an intuitive macro-level classification, they often fall short in representing the nuanced intensity and intra-class variance of professional voice acting. To address this, Figure \ref{fig:vad_violin} utilizes a grouped violin plot to map the continuous VAD dimensions---Valence (negative to positive), Arousal (calm to active), and Dominance (weak to strong), all normalized to a $[0, 1]$ scale---across the seven categorical emotions. 

This dimensional analysis serves to explicitly validate the internal consistency and high annotation quality of the DAR-Animation dataset. As demonstrated in Figure \ref{fig:vad_violin}, the continuous distributions strictly align with established psychological models:
\begin{itemize}
    \item \textbf{Happy} utterances are tightly clustered at high Valence and elevated Arousal.
    \item \textbf{Angry} features predominantly low Valence, but sharply high Arousal and Dominance, accurately capturing aggressive tension.
    \item \textbf{Sad} is characterized by corresponding drops in both Valence and Arousal, reflecting a low-energy, negative affective state.
\end{itemize}
Crucially, the varying widths of the violins visualize the substantial intra-class variance within our dataset. Rather than mapping discrete labels to static acoustic templates, this distribution proves that our dataset captures a continuous spectrum of varying intensities, ranging from mild annoyance to explosive rage within the ``Angry'' category. This fine-grained affective coverage is instrumental for our multi-agent framework, as it forces the model to learn subtle scenario-level emotional transitions rather than memorizing stereotypical tones.

\begin{table*}[t]
\centering
\resizebox{\textwidth}{!}{
\begin{tabular}{ccllccc}
\toprule
\multicolumn{7}{l}{\textbf{Scenario Context \& Character Personas}} \\
\midrule
Scene Desc. & \multicolumn{6}{l}{Judy and Nick confront the mastermind, Bellwether, in a museum. The duo orchestrates a brilliant ruse... baiting a confession.} \\
Judy & \multicolumn{6}{l}{A brilliant and resilient rabbit officer who uses her vulnerability to orchestrate a final sting operation...} \\
Nick & \multicolumn{6}{l}{A master con artist turned hero; his acting skills are crucial as he fakes 'going savage' to trick Bellwether...} \\
Bellwether & \multicolumn{6}{l}{The true mastermind; her voice shifts from sweet and timid to cold, manipulative, and megalomaniacal...} \\
\midrule
\multicolumn{7}{l}{\textbf{Structured Utterance-Level Annotation Workflow}} \\
\midrule
Idx & Char. & Transcript & Director Arc (Instructional Guide) & Emotion & VAD (V, A, D) & Dur. \\
\midrule
17 & Bellwether & ``Come on out, Judy.'' & Smooth, resonant, and radiating an effortless arrogance. & Disgusted & (0.53, 0.69, 0.66) & 2.00s \\
18 & Judy & ``Take the case.'' & Strained, low-volume, and vibrating with authentic pain. & Fearful & (0.34, 0.57, 0.58) & 1.24s \\
19 & Judy & ``Get it to Bogo.'' & Hushed, urgent, and saturated with a final professional plea. & Fearful & (0.35, 0.58, 0.59) & 1.21s \\
20 & Nick & ``I'm not gonna leave you behind...'' & Steady, mid-energy, and radiating unshakable loyalty. & Neutral & (0.32, 0.65, 0.65) & 1.60s \\
21 & Judy & ``I can't walk.'' & Broken, trembling, and leaking physical-vulnerability grief. & Fearful & (0.22, 0.68, 0.67) & 1.37s \\
22 & Nick & ``We'll think of something.'' & Soft, firm, and shimmering with protective cleverness. & Neutral & (0.38, 0.64, 0.64) & 1.00s \\
\bottomrule
\end{tabular}
}
\caption{An Exemplary Instance (\textit{Scene: Zootopia018}) of Scene-level Annotation.}
\label{tab:scenario_example}
\end{table*}
\subsection{Example of Scenario-level Organization}

Rather than arbitrarily slicing the movie into fixed-length chunks or static physical locations, our segmentation strategy is strictly event-centric. A scenario is defined as a continuous block of time in which a single, cohesive narrative event unfolds. The segmentation adheres to the following core principles:

\textbf{Event-Centric Coherence:} A scenario must encapsulate a complete narrative beat or conversational event, such as an escalating argument, a continuous chase sequence, or an ongoing investigation task. Crucially, a scenario is not strictly bound by static spatial limits; if an event moves across different physical locations, such as characters walking from a building to the street while arguing, it remains a single scenario. This ensures the model learns the complete emotional arc of the interaction.

\textbf{Temporal Continuity:} While spatial boundaries can be crossed, the scenario must represent an unbroken, continuous timeline. Any transition that involves a significant temporal leap, including a fade-to-black, a ``next day'' cut, or a time-skip montage, immediately breaks the emotional inertia and thus triggers a scenario boundary. This guarantees that intra-scenario emotional transitions remain physically and logically plausible.

\begin{figure}[t]
    \centering
    \includegraphics[width=0.85\linewidth]{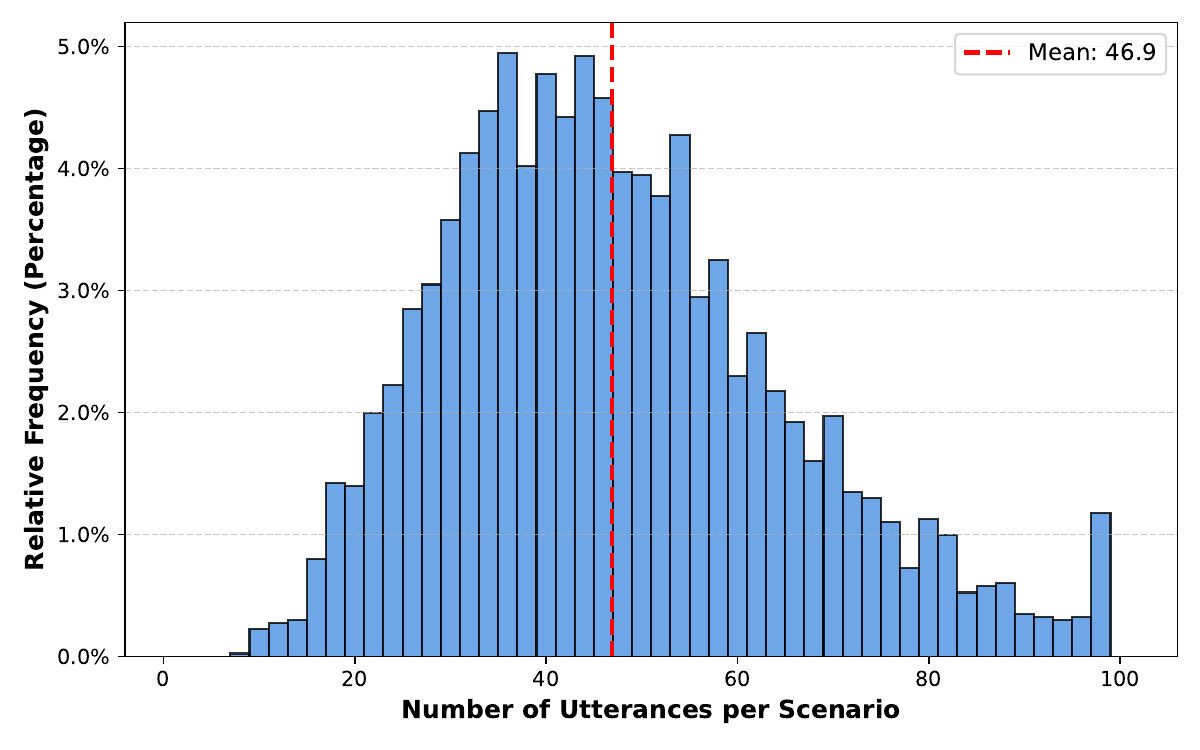} 
    \caption{Histogram detailing the distribution of utterance counts per scenario.}
    \label{fig:scenario_histogram}
\end{figure}

To quantitatively validate this segmentation strategy and our core motivation, Figure \ref{fig:scenario_histogram} illustrates the relative distribution of utterance counts per scenario across the DAR-Animation dataset. The histogram demonstrates a pronounced prevalence of multi-turn interactions(averaging over 45 utterances per scenario) with the vast majority encompassing sustained, continuous dialogues rather than isolated remarks.

To demonstrate the integration of our structured event-based data into the Multi-Agent framework, Table \ref{tab:scenario_example} presents a representative scenario instance (\textit{Scene: Zootopia018}) showcasing our multi-layered annotation schema. Designed for high-fidelity movie dubbing, this schema establishes situational awareness at the Global Level through comprehensive \textit{Scene Descriptions} and detailed \textit{Character Personas}. At the Utterance Level, we introduce the \textit{Director Arc} to provide nuanced stylistic and performance guidance, which is further enriched by fine-grained affective metrics—including categorical \textit{Emotion} labels and continuous \textit{VAD} (Valence, Arousal, Dominance) values—alongside precise \textit{Duration} constraints to ensure cross-modal alignment.

\subsection{Quantitative Comparison with Existing Datasets}

To directly address the limitations of existing benchmarks and demonstrate the necessity of the DAR-Animation dataset, we provide a quantitative comparison in Table \ref{tab:dataset_comparison}. We compare DAR-Animation against three widely used dubbing benchmarks: GRID (a studio-controlled corpus), Chem (a lecture-based video dataset), and V2C-Animation (an utterance-level animated film dataset).

As shown in Table \ref{tab:dataset_comparison}, existing datasets are fundamentally constrained to the \textit{utterance-level}. They lack scenario context, multi-speaker interaction dynamics, and high-dimensional emotional annotations, making them inadequate for training multi-agent conversational frameworks. In contrast, DAR-Animation significantly scales up the data volume (approximately 120 hours and 109,632 utterances) and pioneers the \textit{scenario-level} paradigm. By explicitly grouping utterances into $\sim$2,400 continuous multi-speaker scenarios and providing fine-grained multidimensional annotations (Categorical Emotion, VAD, and Director Arcs), our dataset uniquely bridges the gap between isolated voice cloning and professional, script-driven movie dubbing.

\begin{table*}[h]
\centering
\resizebox{\textwidth}{!}{%
\begin{tabular}{l|c|c|c|c}
\toprule
\textbf{Features / Metrics} & \textbf{GRID} & \textbf{Chem} & \textbf{V2C-Animation} & \textbf{DAR-Animation (Ours)} \\
\midrule
\textbf{Domain} & Studio Recording & Lectures (YouTube) & Animated Films & Animated Films \\
\textbf{Data Granularity} & Utterance-level & Utterance-level & Utterance-level & \textbf{Scenario-level} \\
\textbf{Total Movies / Sources} & 33 Speakers & 1 Speaker & 26 Movies & \textbf{100 Movies} \\
\textbf{Total Duration (Hours)} & $\sim$28 hours & $\sim$9 hours & $\sim$43 hours & \textbf{$\sim$120 hours} \\
\textbf{Total Utterances} & 33,000 & 6,328 & 10,217 & \textbf{109,632} \\
\textbf{Total Scenarios} & N/A (Isolated) & N/A (Isolated) & N/A (Isolated) & \textbf{$\sim$2,400} \\
\textbf{Multi-Speaker Interactions} & No (Single-speaker) & No (Single-speaker) & No (Unstructured) & \textbf{Yes (Extensive dialogues)} \\
\textbf{Emotion Annotations} & None (Neutral) & None (Neutral) & Categorical only & \textbf{Categorical + Continuous VAD} \\
\textbf{Scenario Context Guidance} & None & None & None & \textbf{Director Arc + Character Personas} \\
\bottomrule
\end{tabular}%
}
\caption{Quantitative Comparison between DAR-Animation and existing movie dubbing datasets. (VAD: Valence, Arousal, Dominance).}
\label{tab:dataset_comparison}
\end{table*}

\section{Multi-Agent System Details}

To replicate the collaborative post-production workflow of professional dubbing studios, the proposed DAR-Dub framework deploys a closed-loop multi-agent system consisting of a Director agent and a Reviewer agent.

\subsection{Agent Prompts and Workflows}
The multi-agent collaboration operates through structured prompts guiding the Director (Qwen3-Omni-30B) and the Reviewer (SQ-LLM) agents:
\begin{itemize}
    \item \textbf{Director Initial Guidance:} Directs the agent to analyze the script and scene context to output a JSON containing internal reasoning steps (Intent, Physicality, Acoustic Mapping, and Loyalty) and a structured performance arc in the format: \texttt{"[Acoustic Feature], [Energy], and [Emotion]"}.
    \item \textbf{Director Scoring:} Instructs the agent to evaluate the synthesized audio (scale 0.0--5.0) by integrating three expert sources: Speech Quality Assessment (SQA), Speech Quality Comparison (SQC), and Speech Quality Improvement (SQI).
    \item \textbf{Director Revision:} Guides the agent to identify previous errors (ignored or insufficient instructions) and apply the compensation principle (e.g., over-compensating if previous speech was too flat) to formulate a refined performance arc.
    \item \textbf{Reviewer SQA:} Evaluates overall quality by scoring eight parameters (Overall Quality, Intelligibility, Distortion, Speech Rate, Dynamic Range, Emotional Impact, Expression, and Subjective Experience) on a 1--5 scale.
    \item \textbf{Reviewer SQC:} Performs a comparative assessment of Sample A (previous) and Sample B (current) relative to scene context and video.
    \item \textbf{Reviewer SQI:} Generates actionable, physics-based suggestions for correction (e.g., prosody, pacing, timbre).
\end{itemize}

\subsection{Grading Rubrics and Iteration Control}
The Reviewer rates the voice output from 1.0 to 5.0 across eight dimensions: \textit{Overall Quality} (phonetic fidelity), \textit{Intelligibility} (pronunciation clarity), \textit{Distortion} (presence of artifacts), \textit{Speech Rate} (rhythmic pacing), \textit{Dynamic Range} (volume variance), \textit{Emotional Impact} (affective power), \textit{Expression} (naturalness of prosodic transitions), and \textit{Subjective Experience} (human-like immersion).

To govern the feedback loop and prevent infinite execution cycles, the framework sets the initial acceptance threshold to $4.5$. The system executes a maximum of $3$ retries at the current quality threshold. If the Director's comprehensive score remains below the threshold after $3$ attempts, the target threshold is dynamically reduced by $0.5$ (e.g., from $4.5$ to $4.0$). The iteration loop terminates immediately if a score $\ge$ target score is achieved, or if the target score falls below $1.0$.

\subsection{Dynamic RAG and Leakage Prevention}
To safely accumulate dubbing experience without compromising evaluation integrity, the system adheres to strict cache management and indexing rules:
\begin{itemize}
    \item \textbf{Dynamic Context Accumulation:} Only synthesized samples that achieve a final score of $\ge 4.5$ are cached into the scene buffer as future reference prior.
    \item \textbf{Identity-Masking Retrieval:} During database lookups, any reference vectors belonging to the target speaker are explicitly masked out (similarity scores overridden to $-1\text{e}9$) to prevent self-copying and timbre leakage.
    \item \textbf{Scene Transition Cache Clearing:} When transitioning between scenes during the evaluation phase, the Director's session history is completely cleared via \texttt{reset\_scene()}
. This ensures historical contextual cues do not bleed across disjoint scenes, strictly upholding zero-shot evaluation protocols.
\end{itemize}

\section{Supplementary Experiments}
\subsection{Efficiency and Computational Cost}
\begin{table*}[htbp]
  \centering
  \begin{tabular}{lccccc}
    \toprule
      Methods & VRAM (GB) & Avg. Tokens  & Actor RTF ($\downarrow$) & Total RTF ($\downarrow$) & Avg. Iters ($\downarrow$) \\
    \midrule
    ProDubber  & 1.08 & N/A & 0.18 & 0.18 & 1.00 (Fixed) \\
    \rowcolor{ourblue} Ours (w/o Reviewer) & 2.98 & $\sim$3.9k & 0.22 & 0.55 & 1.00 (Fixed) \\
    \rowcolor{ourblue} Ours & 21.38 & $\sim$8.8k & 0.22 & 1.02 & 1.14 \\
    \bottomrule
  \end{tabular}
   \caption{Comparison of Efficiency and Computational Overhead. (RTF: Real-Time Factor, lower is faster. Actor RTF refers to the acoustic synthesis stage, while Total RTF encompasses LLM interaction and iterative generation latency).}
  \label{tab:efficiency}
\end{table*}
To evaluate the computational footprint of our framework, we employ ProDubber as the primary baseline. Given that our Actor agent inherits ProDubber’s acoustic architecture, this comparison isolates the incremental costs introduced by the Director's strategic guidance and the Reviewer's iterative feedback. Table~\ref{tab:efficiency} summarizes the VRAM usage, token consumption, and Real-Time Factor (RTF).

\textbf{VRAM and Token Consumption.} The token count reflects the average "cognitive overhead" per scenario. For a representative scene comprising approximately 47 utterances, the \textit{Ours (w/o Reviewer)} configuration consumes $\sim$3.9k tokens, primarily dedicated to the Director’s initial scenario-level analysis. In the full pipeline, this increases to $\sim$8.8k tokens, as the Director must process the Reviewer’s textual critiques as additional context. Regarding hardware requirements, the transition to the full framework increases VRAM usage to 21.38~GB. This jump is primarily attributed to the local deployment of the 7B-parameter Reviewer Agent (operating at FP16 precision) to minimize evaluation latency, while the Director Agent is accessed via a remote API.

\textbf{Inference Latency and Iteration Dynamics.} The core acoustic synthesis (Actor RTF) remains highly efficient, with a marginal increase from 0.18 to 0.22 caused strictly by the EmotionGateformer. System-level latency (Total RTF) scales with LLM reasoning and the feedback loop: the Director-only mode reaches 0.55, while the full pipeline averages 1.02. Crucially, an average iteration rate of 1.14 indicates that the Director-Actor tandem successfully passes our rigorous quality threshold ($>4.5$) on the first attempt for 86\% of utterances. The Reviewer intervenes—triggering higher token usage and latency—only for the remaining 14\% of emotionally complex or prosodically demanding cases. Considering that high-fidelity movie dubbing is fundamentally an offline industrial task, we argue that trading near-real-time latency ($RTF \approx 1.0$) for substantial gains in scenario-level emotional consistency is a highly favorable trade-off for professional production.

\subsection{Analysis of Foundation Model Efficiency}
To investigate the impact of model scale on the quality of dubbing guidance, we conducted a scalability study. To rigorously isolate the foundational reasoning capabilities from the compensatory effects of the Reviewer's feedback loop, all evaluations in this section were performed using the non-iterative \textit{Ours w/o Reviewer} configuration. As demonstrated in Table \ref{tab:foundation_model}, we observed a significant performance jump when transitioning from 7B to 30B, with SEACCC and SECT improving by 15.0\% and 43.8\% respectively. Notably, this leap is achieved with only a marginal increase of approximately 26\% in average token consumption.
Furthermore, when deploying the heavyweight Qwen3-VL-235B, the performance gain is minimal, yielding an improvement of merely 0.008 in SEACCC, despite the average token cost surging by more than 3.0 times. This empirical evidence suggests that our DAR-Dub framework, specifically the Director Arcs, effectively saturates the reasoning requirements of the task at the 30B scale. The Qwen3-Omni-30B model thus serves as the optimal foundation, providing a sweet spot that delivers emotional alignment with superior industrial-grade efficiency.

\begin{table}[t]
  \centering
 
  \resizebox{\columnwidth}{!}{
    \begin{tabular}{lcccc}
      \toprule
      Model & Params & SEACCC ($\uparrow$) & SECT ($\downarrow$) & Avg. Tokens \\
      \midrule
      Qwen2.5-Omni  & 7B  & 0.621 & 0.048 & $\sim$3.1k \\
      Qwen3-VL      & 235B & 0.722 & 0.024 & $\sim$11.8k \\
      \rowcolor{ourblue} Ours (Qwen3-Omni) & 30B & 0.714 &0.027 & $\sim$3.9k \\
      \bottomrule
    \end{tabular}
  }
   \caption{Comparison of different foundation models as the Director Agent.}
  \label{tab:foundation_model}
\end{table}

\begin{figure}[t]
    \centering
    \includegraphics[width=\linewidth]{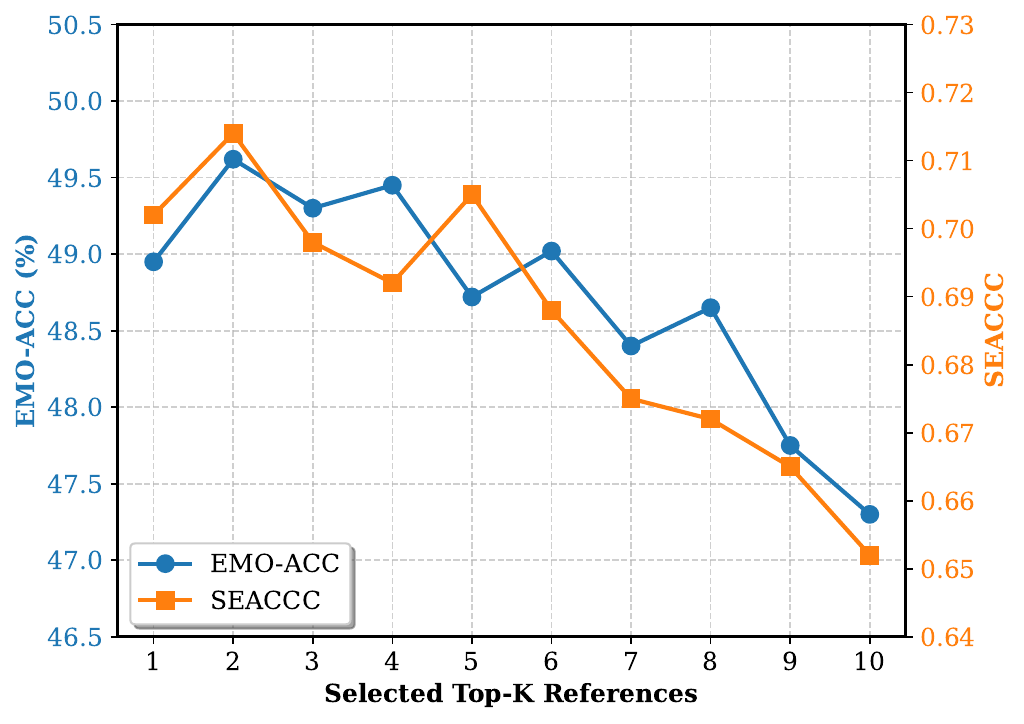} 
    \caption{Analysis of retrieval parameter.}
    \label{fig:top_k_trend}
\end{figure}

\subsection{Impact of Top-$K$ Retrieved References}
To investigate the influence of retrieval pool size on the Actor agent's performance, we varied the number of retrieved reference acoustic emotion vectors $K$ from 1 to 10. To strictly isolate the impact of the retrieval mechanism from the compensatory effects of the iterative feedback loop, all evaluations in this section were conducted using the non-iterative \textit{Ours w/o Reviewer} configuration.

As illustrated in Figure \ref{fig:top_k_trend}, the model's performance, characterized by EMO-ACC and SEACCC, initially improves as $K$ increases, reaching its peak at $K=2$. This indicates that a parsimonious set of highly relevant references effectively provides the necessary acoustic emotional priors for the Actor agent. However, as $K$ exceeds 3, a gradual performance degradation is observed. This decline suggests that retrieving excessive samples introduces redundant information, which dilutes the precision of the scenario-level guidance provided by the Director Arc. Consequently, we set the default retrieval size to $K=2$ to strike an optimal balance between affective clarity and computational efficiency.

\begin{table*}[t]
\centering
\resizebox{\textwidth}{!}{%
\begin{tabular}{l|ccc|ccc}
\toprule
\textbf{Methods} & \multicolumn{3}{c|}{\textbf{Chem Dataset}} & \multicolumn{3}{c}{\textbf{GRID Dataset}} \\
\cmidrule{2-7}
 & \textbf{EMO-ACC} ($\uparrow$) & \textbf{WER} ($\downarrow$) & \textbf{MCD-DTW-SL} ($\downarrow$) & \textbf{EMO-ACC} ($\uparrow$) & \textbf{WER} ($\downarrow$) & \textbf{MCD-DTW-SL} ($\downarrow$) \\
\midrule
Ground-Truth & 96.42 & 4.15 & 0.00 & 98.63 & 21.85 & 0.00 \\
\midrule
StyleDubber & 44.12 & 11.23 & 9.94 & 41.52 & 19.34 & 9.21 \\
ProDubber & 46.85 & 9.48 & \textbf{9.36} & 43.88 & 18.72 & 8.95 \\
Authentic Dubber & 48.21 & 10.42 & 10.05 & 45.45 & \textbf{17.91} & 9.53 \\
\midrule
\rowcolor{ourblue} \textbf{Ours (w/o Reviewer)} & \textbf{49.18} & \textbf{9.25} & 9.82 & \textbf{47.26} & 18.43 & \textbf{8.75} \\
\bottomrule
\end{tabular}%
}
\caption{Zero-Shot Generalization Performance on Chem and GRID datasets. (Bold: best among synthesized models; $\uparrow$ / $\downarrow$ indicates higher/lower is better). Note that DAR-Dub is evaluated in a strict Zero-Shot setting, while baselines are fully supervised on the respective datasets.}
\label{tab:zero_shot}
\end{table*}

\subsection{Objective Metric Alignment Analysis}

\begin{table}[t]
  \centering
  \resizebox{\columnwidth}{!}{
    \begin{tabular}{@{}l cc cc@{}}
      \toprule
      Scenario ID & SEACCC ($\uparrow$) & MOS-GEC ($\uparrow$) & SECT ($\downarrow$) & MOS-ETN ($\uparrow$) \\
      \midrule
      S01 & 0.782 & 3.75 $\pm$ 0.11 & 0.041 & 4.20 $\pm$ 0.12 \\
      S02 & 0.654 & 3.00 $\pm$ 0.12 & 0.061 & 3.39 $\pm$ 0.15 \\
      S03 & 0.882 & 4.51 $\pm$ 0.14 & 0.024 & 3.89 $\pm$ 0.15 \\
      S04 & 0.712 & 3.93 $\pm$ 0.10 & 0.052 & 4.02 $\pm$ 0.11 \\
      S05 & 0.912 & 4.12 $\pm$ 0.15 & 0.021 & 4.60 $\pm$ 0.10 \\
      S06 & 0.810 & 3.51 $\pm$ 0.09 & 0.035 & 3.66 $\pm$ 0.10 \\
      S07 & 0.745 & 3.91 $\pm$ 0.13 & 0.047 & 3.15 $\pm$ 0.14 \\
      S08 & 0.835 & 4.60 $\pm$ 0.12 & 0.032 & 4.21 $\pm$ 0.13 \\
      S09 & 0.901 & 3.97 $\pm$ 0.08 & 0.023 & 4.60 $\pm$ 0.09 \\
      S10 & 0.864 & 3.66 $\pm$ 0.10 & 0.029 & 3.89 $\pm$ 0.11 \\
      \midrule
      \textbf{Pearson $r$} 
      & \multicolumn{2}{c}{\textbf{0.605}} 
      & \multicolumn{2}{c}{\textbf{-0.667}} \\
      
      \textbf{Spearman $\rho$} 
      & \multicolumn{2}{c}{\textbf{0.576}} 
      & \multicolumn{2}{c}{\textbf{-0.652}} \\
      \bottomrule
    \end{tabular}
  }
  \caption{Correlation analysis between proposed objective metrics and subjective human perception.}
  \label{tab:correlation_analysis}
\end{table}
\begin{figure}[t]
    \centering
    \includegraphics[width=\linewidth]{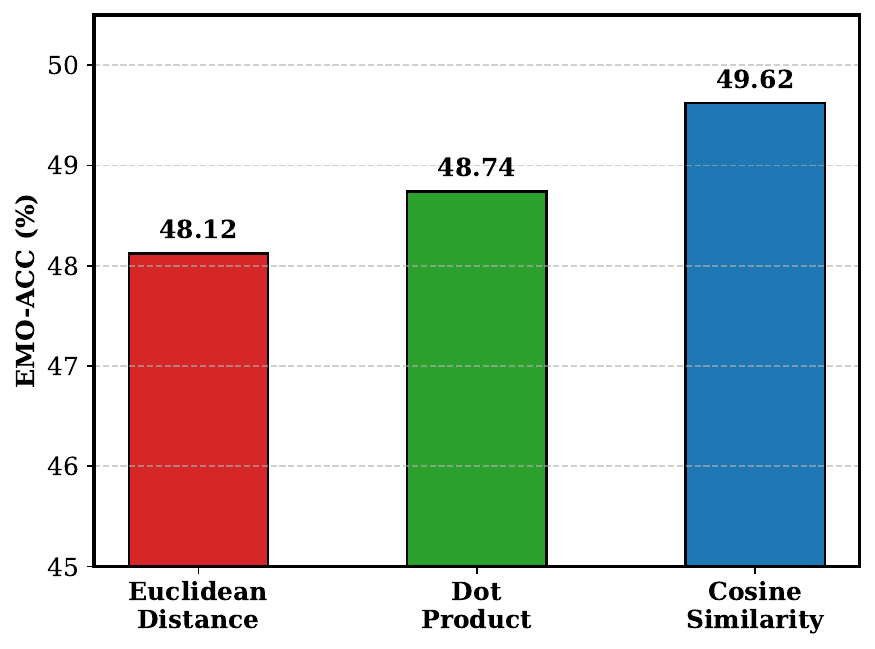} 
    \caption{Comparison of similarity metrics for Director Arc matching.}
    \label{fig:sim_metrics}
\end{figure}

To analyze the alignment between the proposed objective metrics and human perception, we conducted a correlation study between the objective scores (SEACCC/SECT) and subjective MOS. This study was based on evaluations from 20 trained raters across 10 randomly selected scenarios, encompassing approximately 500 utterances. Specifically, SEACCC was benchmarked against MOS-GEC to assess global emotional consistency, while SECT was compared with MOS-ETN to evaluate the naturalness of emotional transitions between consecutive utterances specifically for the same speaker.

As shown in Table~\ref{tab:correlation_analysis}, SEACCC exhibits a moderate positive correlation with MOS-GEC ($r=0.605, \rho=0.576$), indicating a consistent alignment between predicted and perceived global emotional trajectories. Notably, SECT shows a statistically significant negative correlation with MOS-ETN ($r=-0.667, \rho=-0.652$), which demonstrates a meaningful alignment with human perception. Since SECT quantifies the deviation of same-speaker emotional transitions between consecutive utterances, these results indicate that minimizing objective trajectory error leads to perceptually smoother and more natural emotional dynamics, as reflected by the robust inverse relationship with human naturalness ratings.

\subsection{Analysis of Retrieval Similarity Metrics}
To determine the most effective distance metric for the RAG mechanism, we compare Cosine Similarity, Dot Product, and Euclidean Distance for matching the current Director guidance vector $D_{t}$ with the historical database $D_{base}$. Consistent with the Top-$K$ analysis, this evaluation is also conducted on the non-iterative base model to strictly assess the retrieval quality. As illustrated by the bar chart in Figure \ref{fig:sim_metrics}, Cosine Similarity clearly outperforms the other two metrics, achieving the highest EMO-ACC of 49.62\%. Specifically, it provides a noticeable performance gain over Dot Product at 48.74\% and Euclidean Distance at 48.12\%. This superiority stems from the nature of Director Arc embeddings $D_{t}$ which encapsulate high-level semantic and emotional directions; thus, Cosine Similarity effectively captures the angular alignment of these affective tones. These findings validate our choice of Cosine Similarity as the optimal metric for experience-guided retrieval in movie dubbing tasks.

\subsection{Zero-Shot Generalization on Utterance-Level Datasets}

To further validate the robust acoustic and emotional generation capabilities of the DAR-Dub framework, we evaluate its zero-shot generalization performance on the widely used utterance-level Chem and GRID datasets. Recognizing that these datasets consist of isolated utterances lacking multi-speaker scenario context, DAR-Dub is evaluated in a strict zero-shot setting where the scenario-level macro-contextual brewing is bypassed. 

To ensure a concise and highly focused evaluation, we report only three primary metrics that directly reflect fundamental dubbing quality: Emotion Accuracy (EMO-ACC) for affective fidelity, Word Error Rate (WER) for pronunciation clarity, and Mel Cepstral Distortion with Dynamic Time Warping weighted by Speech Length (MCD-DTW-SL) for spectral and temporal alignment quality. 

As shown in Table \ref{tab:zero_shot}, even without being trained on the specific distributions of the Chem or GRID datasets, our DAR-Dub framework (Zero-Shot) achieves highly competitive performance. Notably, it outperforms fully supervised baselines in the majority of metrics across both datasets (e.g., EMO-ACC and WER on Chem; EMO-ACC and MCD-DTW-SL on GRID), while maintaining closely comparable results in the remaining two metrics. This confirms that while our framework is specialized for scenario-level interactions, its foundational acoustic generation and zero-shot temporal alignment capabilities remain remarkably robust, effectively surpassing models that were explicitly fine-tuned on these out-of-domain datasets.

\end{document}